\pdfoutput=1
\documentclass[10pt,a4paper]{article}

\usepackage[T1]{fontenc}
\usepackage[utf8]{inputenc}
\usepackage[margin=2.4cm]{geometry}
\usepackage{amsmath,amsthm,amssymb,bm}
\usepackage{graphicx,booktabs,multirow,float}
\usepackage{microtype}
\usepackage{cite}
\usepackage{xcolor}
\usepackage[font=small,labelfont=bf,labelsep=period]{caption}
\usepackage[colorlinks=true,linkcolor=arxivblue,citecolor=arxivblue,urlcolor=arxivblue,breaklinks=true]{hyperref}

\definecolor{arxivblue}{HTML}{1A4B7C}
\makeatletter
\renewcommand\section{\@startsection{section}{1}{\z@}%
  {-3.5ex \@plus -1ex \@minus -.2ex}%
  {2.0ex \@plus .2ex}%
  {\normalfont\Large\bfseries\raggedright}}
\makeatother

\hypersetup{
  pdftitle={Sampling Principles for Low-Noise Neural Quantum Decoding},
  pdfauthor={Zhong-Yi Ni, Jia-Han Chen, Xin Wang, Jin-Guo Liu}
}

\newtheorem{theorem}{Theorem}
\newtheorem{proposition}{Proposition}
\newtheorem{corollary}{Corollary}

\newcommand{\LER}{\mathrm{LER}}

\begin{document}

\begin{center}
{\LARGE\bfseries Sampling Principles for Low-Noise\\[0.22em] Neural Quantum Decoding\par}
\vspace{1.1em}
{\large
Zhong-Yi Ni$^{1,2}$,
Jia-Han Chen$^{1,2}$,
Xin Wang$^{1}$, and
Jin-Guo Liu$^{1,\ast}$
\par}
\vspace{0.6em}
{\small\itshape
$^{1}$The Hong Kong University of Science and Technology (Guangzhou), Guangzhou 511453, China\\
$^{2}$QudeLeap Research, Shanghai 200030, China\\
$^{\ast}$Corresponding author: \href{mailto:jinguoliu@hkust-gz.edu.cn}{\texttt{jinguoliu@hkust-gz.edu.cn}}
\par}
\end{center}

\vspace{0.8em}
\begin{quote}
\small
\noindent\textbf{Abstract.}\quad A rare syndrome can arise from several fault histories that imply different logical outcomes. Oversampling faults to train a neural decoder can reverse the preferred outcome, even between training ensembles with identical fault-count distributions. We instead condition on the number of active detectors in a mask chosen so that no fault mechanism can trigger two of them. For independent mechanisms, this gives an exact sampler without rejection and preserves the physical posterior at every syndrome. How often can it produce a particular syndrome? Let $k$ be the fewest faults explaining it and $\alpha$ the largest number of its active detectors that can share a mask. For a fixed circuit with mechanism rates linear in noise $p$ to leading order, the optimal sample size at fixed confidence scales as $p^{-(k-\alpha)}$, even with adaptive masks. Across three simulated quantum memories, stratified training reduces logical errors by 64\%--77\% relative to natural training. In a separate surface-code comparison at five matched fault-count distributions, syndrome sampling gives lower mean negative log-likelihood at every setting, including one where hard decisions yield nearly identical error rates.

\vspace{0.55em}
\noindent\textbf{Keywords:}\quad quantum error correction, neural decoding, stratified sampling, posterior preservation, syndrome coverage, surface code
\end{quote}
\vspace{0.6em}

\section{Introduction}

A quantum memory that fails less often also supplies fewer examples of how it fails. Below the threshold for quantum error correction (QEC), increasing the code distance can suppress logical errors despite the growing number of fault locations~\cite{surface,fowler}. On superconducting processors, a distance-seven surface-code memory reached a logical error rate of $0.143\%$ per cycle~\cite{google_below}, and increasing the color-code distance from three to five suppressed logical errors by a factor of $1.56(4)$~\cite{color_experiment}. For a fixed decoder with failure probability $p_{\mathrm{fail}}$ per memory experiment, observing a given expected number of failures requires a number of shots proportional to $1/p_{\mathrm{fail}}$.

What a decoder can learn from each shot depends on the record available to it. In a four-round surface-code experiment on neutral atoms, Bluvstein et al.~\cite{neutral_experiment} combined atom-loss detection with machine learning to demonstrate below-threshold error suppression. Lavasani et al.~\cite{ion_experiment} reported below-threshold operation of trapped-ion color codes at distances three, five, and seven and compared convolutional and transformer decoders with algorithmic methods. A simulator gives us control over the frequency of training examples. \emph{How often can it produce a rare syndrome without changing the odds of the logical outcomes compatible with it?}

\begin{figure}[!t]
\centering
\includegraphics[width=0.84\linewidth]{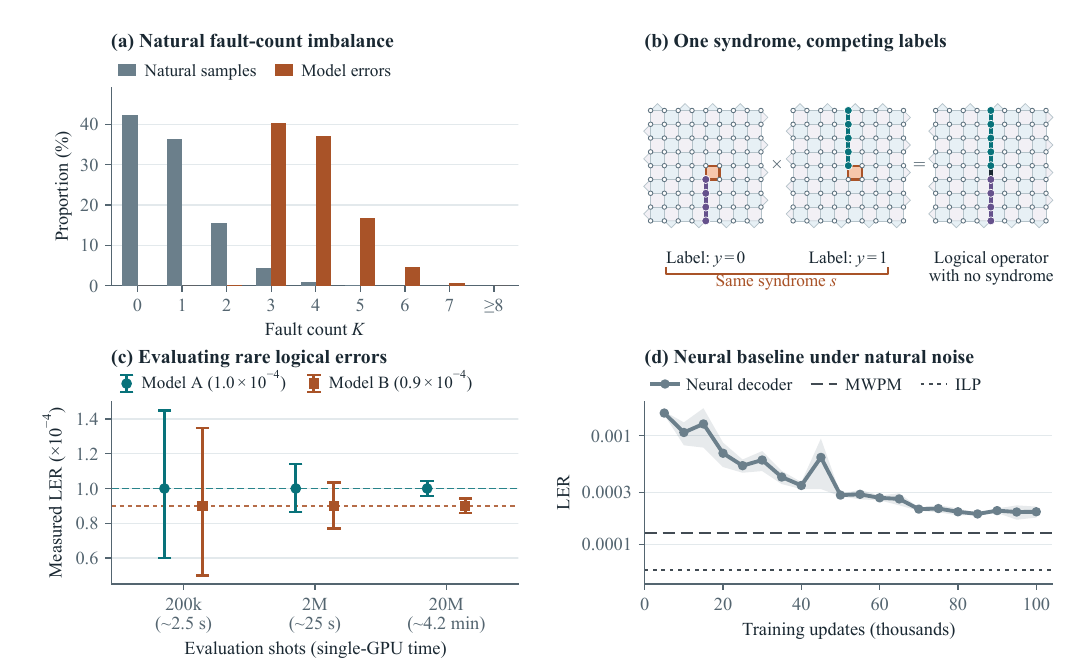}
\caption{(Color online) Low-noise training and evaluation bottlenecks. (a) Shot and logical-error shares by fault count ($d=5$ surface code, 5M shots). (b) Two chains on $d=9$ surface code yielding the same syndrome (orange plaquette) and opposite labels. (c) Central 95\% binomial intervals for $\LER=1.0\times10^{-4}$ vs.\ $0.9\times10^{-4}$ with single-GPU $d=5$ evaluation times. (d) $d=5$ natural training vs.\ classical decoders on 20M test shots ($\pm 1$ SEM, four seeds).}
\label{fig:bottleneck}
\end{figure}

In an early $d=5$ surface-code test, just 5.45\% of five million shots contained three or four faults, yet accounted for 77.53\% of logical errors after physical-noise training (Figure~\ref{fig:bottleneck}(a)). A simulator can readily supply more multi-fault shots, but doing so can alter the target decision. Because two fault histories can yield the same syndrome (active-detector record) while differing by a logical operator (Figure~\ref{fig:bottleneck}(b)), a maximum a posteriori (MAP) decoder sums probabilities over all compatible histories in each logical class~\cite{bravyi_map}; upweighting higher-fault histories can tip that balance.

Practical decoders use methods such as minimum-weight perfect matching (MWPM) for surface codes~\cite{sparse}, belief propagation with ordered statistics decoding (BP+OSD)~\cite{bposd}, and matching-based decompositions for color codes~\cite{color,chromobius}. A neural decoder learns which logical outcome to predict from labeled examples~\cite{torlai,baireuther,chamberland,compare,cnn,alpha,varbanov,lange,wang_loss}. Its training distribution $Q$ thus plays two roles. For a syndrome $s$, the logical posterior $Q(y\mid s)$ determines which label an ideal classifier would predict. The expected number of occurrences $NQ(s)$ in $N$ examples measures how much opportunity the network has to learn that prediction. We call this second quantity syndrome coverage.

Prior work has examined raising the simulated noise rate~\cite{peters}, curriculum schedules across code distances~\cite{curriculum,senior}, and low-noise mutual-information scaling~\cite{predictive}, while splitting methods~\cite{mayer} and syndrome resampling~\cite{resampling} target failure-rate estimation or post-decoding reweighting. In contrast, our resource is the simulator draw count needed to generate unweighted, posterior-preserving training examples before decoding, avoiding both elevated-noise label distortion~\cite{peters} and post-hoc filtering traps (e.g., training only on failures of a deterministic decoder $f$ leaves label $1-f(s)$ at every retained $s$ with no record of when $f$ succeeded).

We compare two pre-decoding samplers. Fault-count-stratified sampling (FSS) prescribes how often each fault count occurs while preserving conditional histories within each count, which can still shift logical posteriors when multiple counts share a syndrome. Weighting histories purely by their syndrome preserves the physical posterior by covariate shift~\cite{covshift}. Our solution, posterior-preserving syndrome stratification (PSS), selects a detector mask in which no fault mechanism can trigger two detectors; for independent mechanisms, two conditional draws sample exact histories with a chosen activation count without rejection, including cancelling faults.

For a fixed circuit with mechanism rates linear in $p$, natural sampling needs order $p^{-k}$ draws to visit a syndrome requiring $k$ faults; an optimal disjoint mask reduces this to $p^{-(k-\alpha)}$, where $\alpha$ is the largest independent set among its active detectors, and adaptive feedback cannot improve the exponent (though binary linear combinations of detectors can). Empirically, matching the full fault-count law still yields markedly better predicted probabilities under PSS, whereas matching only the mean count flips the PSS--FSS ranking between surface and color codes, an inversion explained by the mask cutoff that motivates choosing masks and counts directly from a coverage requirement.

\section{Logical posteriors and the cost of sampling rare syndromes}

\subsection{Fault histories, supervised labels, and target risk}

We use a standard circuit-level stochastic noise model in which single- and two-qubit Clifford gates, pre-round data idling, measurements, and resets experience depolarizing or Pauli-flip noise parameterized by a single rate. Let $p$ denote the target physical noise rate and $q$ the sampling noise rate of a fixed-noise baseline with $q=p$ for natural training and $q=\beta p$ for elevated noise, where $\beta>1$. We evaluate three $d$-round core benchmarks: rotated surface-code logical-$Z$ memory circuits~\cite{surface,fowler} at $d=5, p=0.001$ and $d=7, p=0.002$, and a $d=7, p=0.001$ color-code memory circuit with cyclic $X/Y/Z$ stabilizer checks (XYZ)~\cite{color,stim}. Appendix~C also examines zero-shot transfer of the $d=7$ surface-code models to $p=0.001, 0.0005$ and a higher-noise $d=5$ control at $p=0.005$.

Using Stim~\cite{stim}, we compile a detector error model (DEM) from each noisy circuit. We assume independence at the level of the compiled mechanisms. A single mechanism can affect many detectors, and several mechanisms can cancel at one detector. Let the DEM contain $n_{\mathrm{det}}$ detectors and $m$ independent Bernoulli fault mechanisms with trigger probabilities $r_j \in (0, 1/2)$ at target noise $p$. Writing $e \in \{0,1\}^m$ for the fault-activation vector of a single shot, its joint probability is
\begin{equation}
   P_p(e)=\prod_{j=1}^{m} r_j^{e_j}(1-r_j)^{1-e_j}.
   \label{eq:dem}
\end{equation}
Let $H \in \mathbb{F}_2^{n_{\mathrm{det}}\times m}$ be the detector parity-check matrix and $L \in \mathbb{F}_2^{1\times m}$ the logical observable matrix. Over $\mathbb{F}_2$, the observable syndrome and unobserved physical logical label are $s=He$ and $y=Le$, respectively. The integer fault count $K=\sum_{j=1}^m e_j$ counts activated physical mechanisms in that shot. Given a neural decoder with parameters $\theta$ outputting a real logit $z_\theta(s)$ and hard decision $\widehat{y}_\theta(s)=\mathbf{1}\{z_\theta(s)>0\}$, the target logical error rate (LER) of a full memory experiment at noise $p$ is
\begin{equation}
   \LER_p(\theta)=\Pr_{(s,y)\sim P_p}\{\widehat{y}_\theta(s)\ne y\}.
   \label{eq:ler}
\end{equation}
Conditioned on $s$, the Bayes-optimal exact logical MAP decision~\cite{surface,bravyi_map} sums probabilities over all compatible fault histories in each logical class:
\begin{equation}
   y_{\mathrm{MAP}}(s)=\arg\max_{\ell\in\{0,1\}}
      \sum_{e:\,He=s,\,Le=\ell}P_p(e).
   \label{eq:map}
\end{equation}
Each training example consists of a sampled pair $(s,y)$ even when summing Eq.~\eqref{eq:map} is impractical. We retain the physical label throughout standard training and all test evaluations. In particular, a disagreement with a classical decoder counts as a neural decoding error only if the neural prediction differs from $y$. Our classical references are MWPM~\cite{sparse} for both surface codes, single-history minimum-cost integer linear programming (ILP)~\cite{highs} for the distance-five surface code, and BP+OSD-0 and tuned order-2 combination-sweep BP+OSD (BP+OSD-CS(2))~\cite{bposd} for the color code (Stim's non-CSS cyclic-XYZ color-code circuit lacks the CSS $X/Z$ color-face separation required by Chromobius~\cite{chromobius}). Appendix~A documents exact Stim DEM flags, the conditional $P_p(e\mid K=k)$ sampler, and all search and architecture hyperparameters.

Because the network observes only $s$ while Eq.~\eqref{eq:map} sums over all compatible DEM fault counts $K$, reweighting different values of $K$ can shift the logical balance at the same syndrome.

\subsection{Fault-count stratification and the decision boundary}

\begin{figure}[!t]
\centering
\includegraphics[width=0.88\linewidth]{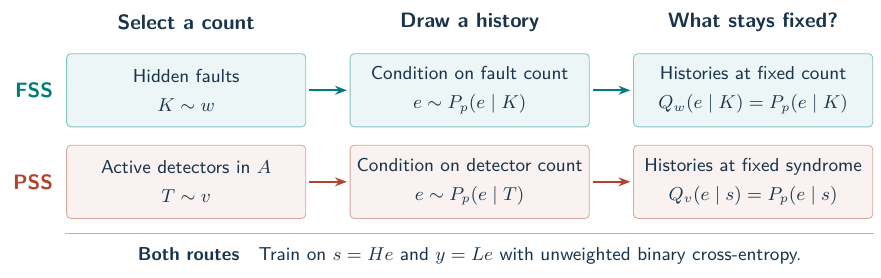}
\caption{(Color online) Two ways to enrich multi-fault training examples. FSS selects a fault count $K$ and preserves the relative probabilities of histories within each sampled count. PSS selects a count $T$ of active detectors in a mask $A$. Since $T$ is determined by the syndrome $s$, all histories producing $s$ retain their relative probabilities. Both methods use the simulated logical label.}
\label{fig:framework}
\end{figure}

In FSS (Figure~\ref{fig:framework}), a vector $w=(w_0,\dots,w_{K_{\max}})$ specifies the fraction of training examples at each count, with $w_k\geq0$ and $\sum_k w_k=1$. We set $K_{\max}=13$ and $25$ for the distance-five and distance-seven surface codes, respectively, and $24$ for the color code. Within each block we allocate shots according to $w$, draw histories from the target conditional distribution $P_p(e\mid K=k)$ in Eq.~\eqref{eq:dem}, and shuffle the shots. The training distribution is
\begin{equation}
   Q_w(e)=\sum_{k=0}^{K_{\max}} w_k P_p(e\mid K=k).
   \label{eq:quota}
\end{equation}
During training we minimize unweighted binary cross-entropy (BCE) against physical labels. We omit inverse-probability weights because the ratios $P_p(K=k)/w_k$ on sampled strata can span orders of magnitude at low noise. To see what the network then learns, write $\pi_k=P_p(K=k)$ and $\omega(e)=w_{K(e)}/\pi_{K(e)}$, taking $w_k=0$ above the cutoff. Thus $Q_w(e)=P_p(e)\omega(e)$. The same calculation applies to elevated noise with $\omega(e)=P_q(e)/P_p(e)$ on a common history space. This ratio can vary even within a count when the mechanisms have different rates.

\begin{proposition}[Posterior shift and logical decisions]
\label{prop:shift}
For $Q_w(s)>0$, the change in flip probability is
\begin{equation}
   Q_w(y=1\mid s) - P_p(y=1\mid s)
   = \frac{\mathbb{E}_p[y\,\omega(e)\mid s]}{\mathbb{E}_p[\omega(e)\mid s]} - \mathbb{E}_p[y\mid s]
   = \frac{\mathrm{Cov}_p(y, \omega(e)\mid s)}{\mathbb{E}_p[\omega(e)\mid s]}.
   \label{eq:post-shift}
\end{equation}
Write $\eta_s=P_p(y=1\mid s)$ and denote the shift in Eq.~\eqref{eq:post-shift} by $\Delta_s^{\rm post}$. The physical and training laws have strictly opposite MAP preferences exactly when
\[
 (2\eta_s-1)(2\eta_s+2\Delta_s^{\rm post}-1)<0.
\]
For any binary decision rule $f$ with target error $R_p(f)$ and a physical MAP rule $f_p$,
\[
 R_p(f)-R_p(f_p)
 =\sum_s P_p(s)\,|2\eta_s-1|\,\mathbf 1\{f(s)\ne f_p(s)\}.
\]
\end{proposition}
Equation~\eqref{eq:post-shift} follows directly by dividing the weighted joint and syndrome probabilities: a nonzero conditional covariance shifts the posterior, and crossing $1/2$ reverses the MAP decision. The excess-risk identity weights each disagreement by its physical margin $|2\eta_s-1|$ (including records omitted by a truncated sampler).

\subsection{Posterior-preserving syndrome stratification}

Equation~\eqref{eq:post-shift} suggests choosing a weight that depends only on the observable syndrome $s=He$. For any positive function $g(s)$, define
\begin{equation}
   Q_g(e) = \frac{P_p(e)\,g(He)}{Z},
   \qquad
   Z = \sum_{e} P_p(e)\,g(He).
   \label{eq:syndrome-weight}
\end{equation}
At fixed $s$, every compatible fault history receives the identical factor $g(s)/Z$, so $\mathrm{Cov}_p(y, g(He)\mid s) = 0$ and conditioning gives
\begin{equation}
   Q_g(y\mid s) = \frac{P_p(y,s)\,g(s)/Z}{P_p(s)\,g(s)/Z} = P_p(y\mid s).
   \label{eq:post-preserve}
\end{equation}
A common factor cancels even before we sum histories by logical class, so $Q_g(e\mid s)=P_p(e\mid s)$ for every target record. This is a sufficient condition for Eq.~\eqref{eq:post-preserve}. The logical posterior alone can also be preserved through cancellations in the covariance in Eq.~\eqref{eq:post-shift}.

Because a single physical fault can trigger multiple detectors, total syndrome weight $|s|$ does not directly lower-bound $K$. To construct an observable count that certifies multi-fault events while permitting exact sampling, we choose a detector subset $A$ (a mask) whose incident mechanism sets $G_i = \{j : H_{ij}=1\}$ are pairwise disjoint, and define the masked syndrome weight
\begin{equation}
   G_i \cap G_{i'} = \emptyset \quad (i\neq i',\; i,i'\in A),
   \qquad
   T(s) = \sum_{i\in A} s_i.
   \label{eq:mask-t}
\end{equation}
Each active detector in $A$ requires at least one fault in its own disjoint group $G_i$, which enforces $K \ge T(s)$. Let $\rho_t = P_p(T=t)$. Reserving a natural-sampling fraction $\epsilon \in (0,1)$ and assigning the remaining $1-\epsilon$ share to forced stratum proportions $\tilde{v}_t$ yields total proportions $v_t = \epsilon\rho_t + (1-\epsilon)\tilde{v}_t$ and training distribution
\begin{equation}
   Q_v(e) = \sum_{t} v_t P_p(e\mid T=t) = P_p(e)\,\frac{v_{T(s)}}{\rho_{T(s)}}.
   \label{eq:pss-dist}
\end{equation}
We assign positive mass only to attainable counts ($\rho_t>0$). When the mask is drawn independently with probabilities $\lambda_A$, the ratio of training to physical probability for a history with syndrome $s$ is
\[
 \Lambda(s)=\sum_{A:\lambda_A>0}\lambda_A\,\frac{v_{A,T_A(s)}}{\rho_{A,T_A(s)}}\geq\epsilon .
\]
Here $T_A$, $v_{A,t}$, and $\rho_{A,t}$ denote the count and the two count distributions for mask $A$. This ratio depends only on $s$, so Eq.~\eqref{eq:post-preserve} holds for the mixture. Disjointness is required within each mask for our sampling algorithm. Different masks may overlap without affecting posterior preservation.

Any record excluded by every forced window receives only the natural component $Q_v(s)=\epsilon P_p(s)$, preserving its exact posterior at $\epsilon$ times its natural frequency. For any predicted probability $h(s)\in(0,1)$, excess population BCE obeys $\mathcal E_Q(h)=\mathbb E_{s\sim P_p}[\Lambda(s)D_{\rm KL}({\rm Bern}(\eta_s)\Vert{\rm Bern}(h(s)))]\ge\epsilon\,\mathcal E_P(h)$ (and similarly for any nonnegative loss), so small $\epsilon$ preserves the posterior while bounding target error only up to a $1/\epsilon$ factor ($20\times$ at $\epsilon=0.05$).

\begin{figure}[!t]
\centering
\includegraphics[width=0.88\linewidth]{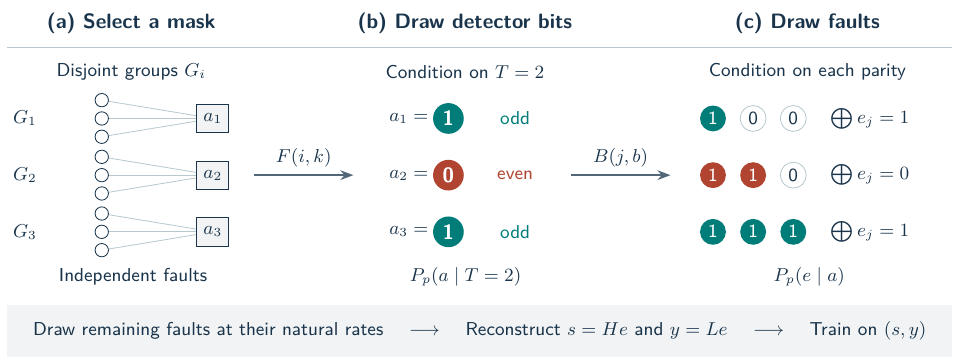}
\caption{(Color online) One conditional draw in the syndrome sampler. (a) The circles represent independent fault mechanisms. Each belongs to at most one selected detector group. (b) The count recursion $F$ selects two active detectors, here the first and third. (c) The parity recursion $B$ draws a compatible history in each group. Two faults cancel at the middle detector, which reads zero even though both faults contribute to the history. The example shows one possible draw. The conditional probabilities of the draws follow from the individual mechanism rates (Appendix~E).}
\label{fig:sampler}
\end{figure}

For the distance-five surface code, $P_p(T=8)\approx9.0\times10^{-13}$. Rejection sampling would therefore require about $1.1\times10^{12}$ trials per accepted shot on average. The independent DEM permits a direct construction.

\begin{proposition}[Exact conditional sampling]
\label{prop:dp}
For a mask with nonempty, disjoint incident sets and any chosen maximum count $t_{\max}\le |A|$, the two recursions in Appendix~E draw exactly from $P_p(e\mid T_A=t)$ for any attainable $t\le t_{\max}$. They require $O(|A|t_{\max}+m)$ preprocessing time and storage per mask and $O(|A|+m)$ operations per draw before syndrome reconstruction. Mixing these conditionals with a positive natural fraction as in Eq.~\eqref{eq:pss-dist} preserves $P_p(e\mid s)$ and hence $P_p(y\mid s)$.
\end{proposition}

Disjoint groups of independent mechanisms have independent parities $a_i=\bigoplus_{j\in G_i}e_j$ with activation probabilities $u_i=\tfrac12[1-\prod_{j\in G_i}(1-2r_j)]$.

As illustrated in Figure~\ref{fig:sampler}, backward table $F(i,k)$ first samples the $t$ active detectors weighted by their exact activation probabilities, and parity table $B(j,b)$ then samples compatible faults within every group (including even-parity cancelling histories at inactive detectors); free mechanisms outside the mask are drawn at their natural rates, and $(s,y)=(He,Le)$ is reconstructed. Because $T$ is determined by $a$, $P_p(a\mid T=t)P_p(e\mid a)=P_p(e\mid T=t)$ (Appendix~E).

Appendix~G further derives the sharp population-loss penalty for a wrong decision under a fixed PSS mixture: doubling a record's sampling ratio $\Lambda(s)$ doubles its minimum excess cross-entropy penalty at the $1/2$ boundary, connecting coverage directly to decision accuracy.

\subsection{How detector overlap limits syndrome coverage}
\label{sec:access}

Connect two detectors in a graph if one mechanism can trigger both; a valid mask is an independent set of this graph. Let $t_{\min}$ be the lowest forced activation count and $k_*(s)=\min_{e:He=s}K(e)$. Because every active masked detector requires a distinct fault in every compatible history, $T_A(s)\le k_*(s)\le K(e)$. Consequently, $k_*(s)<t_{\min}$ implies $Q_v(s,y)=\epsilon P_p(s,y)$ for both labels, and at every attainable $k<t_{\min}$, $Q_v(K=k)=\epsilon P_p(K=k)$ with $Q_v(s,y\mid K=k)=P_p(s,y\mid K=k)$.

Even when $k_*(s)\ge t_{\min}$, shared mechanisms can block forced draws: for mechanisms $100$, $010$, and $111$, the record $110$ needs two faults, yet its two active detectors share mechanism $111$ and cannot share a mask. Letting $\alpha_s\le k_*(s)$ be the maximum independent-set size among the active detectors of $s$, a valid mask with $T_A(s)=t\ge 1$ exists if and only if $\alpha_s\ge t$ (active mask members form an independent set, and conversely any $t$-element independent set is a valid mask).

Fix a finite, nonempty target set $\mathcal S$ of attainable syndromes. We count fresh draws needed to see every target at least once at a chosen confidence level.

Let $\mathcal B$ be a nonempty finite library of pairs $b=(A,t)$ with valid masks and $\rho_b=P_p(T_A=t)>0$. A draw using $b$ is natural with probability $\epsilon$ and otherwise conditioned on $T_A=t$. The empty mask with $t=0$ gives a purely natural draw. Define
\[
 I_b(s)=\mathbf 1\{T_A(s)=t\},\qquad
 \Lambda_b(s)=\epsilon+(1-\epsilon)I_b(s)/\rho_b,\qquad
 \gamma_s=\max\bigl(\{0\}\cup\{t:(A,t)\in\mathcal B,\ T_A(s)=t\}\bigr).
\]
The probability of a visit under pair $b$ is $P_p(s)\Lambda_b(s)$. A policy can choose any distribution on $\mathcal B$ from past observations before generating a fresh shot. Conditional on that past, the new history still receives a factor depending only on its syndrome. Equation~\eqref{eq:post-preserve} therefore holds at every draw.

\begin{theorem}[Low-noise sample size]
\label{thm:exponent}
Fix the circuit, library, target set, $0<\epsilon<1$ and $0<\delta<1$. Suppose $r_j(p)=c_jp+O(p^2)$ with $c_j>0$ for every mechanism. Let $N_*(p)$ be the smallest number of draws for which some policy visits every $s\in\mathcal S$ at least once with probability at least $1-\delta$. Then
\[
 N_*(p)=\Theta(p^{-D}),\qquad D=\max_{s\in\mathcal S}\{k_*(s)-\gamma_s\}.
\]
With all valid masks and attainable counts, $\gamma_s=\alpha_s$.
\end{theorem}

Because each minimum history has probability $\Theta(p^{k_*(s)})$ and conditioning on $t$ disjoint activations divides by $\Theta(p^t)$, every conditional visit probability obeys $\Pr(s_{i+1}=s\mid\mathcal F_i)=O(p^{k_*(s)-\gamma_s})$ uniformly in the past; a union bound gives the lower bound, and a positive static mixture attains the matching exponent (Appendix~G).

\emph{Changing the detector coordinates.} For target $110$ above, disjoint masks only reduce draws from $O(p^{-2})$ to $O(p^{-1})$, whereas forcing the two parities $s_1\oplus s_3$ and $s_2\oplus s_3$ cancels fault $111$ and hits $110$ with probability $1-r_3\to 1$. More generally, if the sampler conditions on binary linear combinations $Rs$ with $k_R(s)=\min_{e:RHe=Rs}K(e)$ and $r=\mathrm{rank}(RH)$, the forced probability of $s$ is $\Theta(p^{k_*(s)-k_R(s)})$, and no weighting based solely on $Rs$ can improve this order.

\begin{corollary}[Minimum number of parity constraints]
\label{cor:rank}
Under the noise assumptions of Theorem~\ref{thm:exponent}, keeping the target probability bounded away from zero as $p\to0$ requires $r\ge k_*(s)$. At equality, this is possible exactly when a basis of the rows of $RH$ has pairwise disjoint fault supports and the target activates every basis row.
\end{corollary}

Appendix~H proves Corollary~\ref{cor:rank} and gives an $O(m 2^r)$ exact conditional sampler for overlapping supports; all benchmark masks below use the original detectors.

\subsection{Sampling distributions in the benchmark circuits}
For FSS we evaluate 28 candidate proportion vectors in two 10k-update runs each. We fit a Gaussian-kernel regression model to development error following RegMix~\cite{regmix} and average the 50 best predicted vectors. We use FSS for this fitted distribution in the benchmark tables. The matched-$K$ control instead copies PSS count probabilities exactly. Appendix~F describes the search, direct sweep, DoReMi~\cite{doremi}, and DeMix~\cite{demix}. On the distance-five surface code the 10k means of RegMix, direct sweep, and DoReMi agree within one standard error.

For PSS, greedy coloring in descending order of detector degree partitions the detector graph into masks, one per color. The distance-five and distance-seven surface codes use 9 and 11 masks, respectively, and the color code uses 15. We mix shots across masks within each 1,000-update block and retain a natural fraction $\epsilon=0.05$. The forced windows for $T$ are 6--10, 11--15, and 4--8, respectively. We choose the mixture to match the mean fault counts $\bar K=8.36$, $16.74$, and $6.63$ selected by FSS (Appendix~E). The only quantity passed from the FSS search to PSS is the scalar $\bar K$. The masks, natural fraction, and forced windows also enter PSS, so matching this scalar leaves the shape of the fault-count distribution free to vary.

Separately, Appendices~D and~F evaluate single-history cost filtering certified by HiGHS ILP~\cite{highs} and within-count selection controls against unweighted BCE, focal loss~\cite{focal}, and gradient-based selection~\cite{reweight,less}.

\subsection{Neural decoders and paired comparisons}

Each benchmark decoder embeds detection events, validity masks, and normalized 3D coordinates into a 4D tensor fed to a four-block 3D residual CNN~\cite{cnn,resnet} with 8-group GroupNorm~\cite{groupnorm}, GELU activations~\cite{gelu}, and a 64-unit readout head (670,593--1,276,801 parameters; Appendix~A lists exact tensor shapes, and Appendix~B tests a LeakyReLU head~\cite{leakyrelu}). All standard runs use FP32, batch size 256, AdamW~\cite{adamw} (weight decay $10^{-4}$), 1k-update linear warmup to $3\times 10^{-4}$, and a 200k-update cosine decay to $3\times 10^{-5}$ on fresh 1,000-update data blocks.

Core benchmarks share four paired initialization seeds (seeds~0--3) and 20M-shot locked target test sets (Figure~\ref{fig:bottleneck}(c); intermediate 5k checkpoints on $d=7$ surface score 2M shots, with 10k/100k endpoints on all 20M). Shaded bands and error bars denote $\pm 1$ SEM across paired seeds; 100k PSS-vs.-FSS comparisons report nominal paired $p$-values and seed counts (per-seed records and multiplicity adjustment in Appendix~E), while Appendix~A documents the Satterthwaite~\cite{satterthwaite}, Bonferroni~\cite{bonferroni}, and McNemar $z_{\mathrm{M}}$ procedures used in the supplementary ablations.

\section{What changes when training examples are redistributed}

We first hold the entire fault-count distribution fixed to isolate what it leaves undetermined. We then compare FSS and PSS at the same mean count across three memory circuits. The cutoff in Section~\ref{sec:access} distinguishes two possible interpretations of those comparisons. A record can benefit from being sampled directly, or its prediction can change when the network trains on other records.

\subsection{What matching every fault count leaves undetermined}

\begin{table}[!htbp]
\centering
\caption{Two records in the same distance-three surface code (Appendix~E). Only the indicated detector fires. For detector~2 the decision is optimal under each sampling law. For detector~5 it is the prediction of every network in 32 paired runs. Visits give the mean count per training run. Dashes mark the exact population comparison.}
\label{tab:records}
\small
\setlength{\tabcolsep}{10pt}
\begin{tabular}{@{}llccc@{}}
\toprule
Record & Sampling rule & Flip probability & Visits & Decision \\
\midrule
Detector 2 & PSS & 0.00336 & --- & MAP 0 \\
           & Matched $K$ & 0.53445 & --- & MAP 1 \\
\midrule
Detector 5 & Partial coverage & 0.9972 & 28 & Learned 0 \\
           & Full coverage & 0.9972 & 485 & Learned 1 \\
\bottomrule
\end{tabular}
\end{table}

Table~\ref{tab:records} separates a change in the optimal decision from a failure to learn it. In a two-round distance-three surface-code memory, we compute the joint probabilities of the logical label and all $2^{16}$ syndromes (Appendix~E). We compare PSS with a control that copies its entire fault-count distribution and draws histories at each count from $P_p(e\mid K)$. Appendix~E derives the matching weights from the joint law of the fault and detector counts. The control uses the FSS conditional sampling rule over the full count range, without RegMix or the cutoff used in the optimized benchmarks.

Consider the record in which only detector~2 fires. Detector~2 lies outside the mask, so the masked count is $T=0$. The forced component of PSS assigns 95\% of training shots to $T=2$, leaving this record accessible only through the 5\% natural component. Every compatible history retains the same fraction of its target mass. The conditional logical flip probability therefore remains $0.00336$. The matched-$K$ control increases the weight of two-fault histories relative to one-fault histories by a factor of about 2,968, raising the probability to $0.53445$. Evaluating both MAP rules on the target distribution gives LERs of $0.04582\%$ and $1.625\%$, respectively. In Proposition~\ref{prop:shift}, the shift is large enough to change the sign of the decision margin. The size of the penalty depends on the tilt (Appendix~E).

By Proposition~\ref{prop:shift}, detector~2's physical margin $|2\eta_s-1|=0.99328$ incurs nearly one excess error per occurrence, and the two MAP risks bound their total disagreement probability $P_{\mathrm{dis}}$ via $|R_1-R_2|\le P_{\mathrm{dis}}\le R_1+R_2$ (1.579\%--1.671\%). Detector~5 (flip probability $0.9972$) illustrates coverage failure: across 32 paired runs, every network predicted 0 under partial mask coverage (28 visits/run) versus 1 under full coverage (485 visits/run, a 17-fold loss-penalty difference; Appendix~G). Even presentation order matters: with all six masks fixed, shuffling across masks cut mean LER from 0.2904\% to 0.0959\% (matched-$K$: 0.0933\%).

\begin{figure}[!htbp]
\centering
\includegraphics[width=0.85\linewidth]{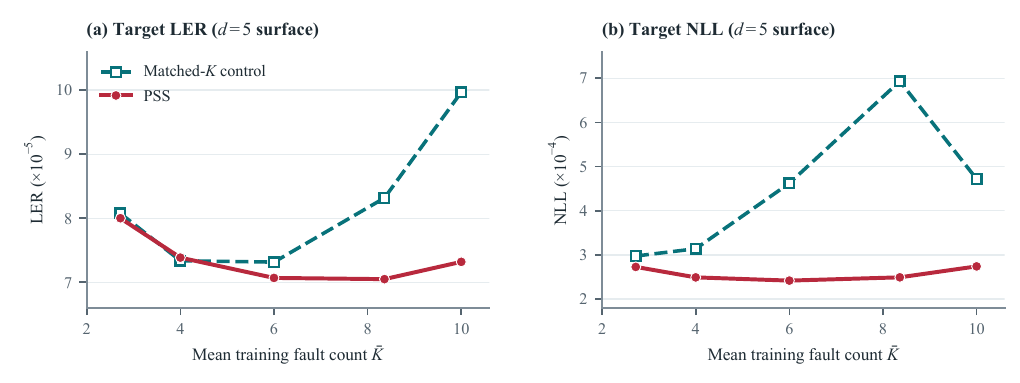}
\caption{(Color online) Sampling at identical fault-count distributions on the distance-five surface code ($p=0.001$). At each mean count $\bar K$, the control matches the full PSS distribution of $K$ and retains the physical distribution within each count. Panels show (a) logical error rate and (b) negative log-likelihood on the same 20 million target shots, averaged over four paired seeds after 100k updates. Appendix~E, Table~E1 gives the values and tail probabilities.}
\label{fig:pss-density-sweep}
\end{figure}

\emph{What do hard decisions miss?} Figure~\ref{fig:pss-density-sweep} compares the probabilities assigned to the observed logical labels on the same physical test shots. For each of five mean fault counts $\bar K\in\{2.72,4,6,8.36,10\}$, the control reproduces the full PSS count distribution, including $K>13$. The expected negative log-likelihood (NLL) is the sum of the physical conditional entropy and the mean KL divergence from the physical posterior to the prediction. The entropy is common to both methods.

PSS has lower mean target NLL at all five settings (Figure~\ref{fig:pss-density-sweep}(b), Table~E1). At $\bar K=4$, the control has a slightly lower mean LER, $7.336\times10^{-5}$ versus $7.385\times10^{-5}$ for PSS. The ordering reverses for NLL, $3.139\times10^{-4}$ versus $2.491\times10^{-4}$. Moving a prediction toward the true conditional probability can improve expected log loss without crossing the decision boundary.

The largest NLL ratio occurs at $\bar K=8.36$, where the control gives $6.931\times10^{-4}$, about 2.8 times the PSS value of $2.492\times10^{-4}$. At $\bar K=10$, the control NLL decreases to $4.717\times10^{-4}$ even as its LER climbs to $9.966\times10^{-5}$ (Figure~\ref{fig:pss-density-sweep}(a), compared with $7.319\times10^{-5}$ and $2.740\times10^{-4}$ for PSS), reflecting less extreme log-loss penalties on misclassified shots as the higher-uncertainty $K>13$ training tail expands from $0.916\%$ to $8.75\%$ (Table~E1). Double faults contribute $0.0380\times10^{-5}$ and $0.2942\times10^{-5}$, respectively. Matching the full count law rules out a difference in fault-count tails as the explanation. The two samplers can still give a syndrome different frequencies and different conditional label probabilities. Thus the count histogram alone predicts neither the logical decision in Table~\ref{tab:records} nor the quality of a network's predicted probabilities in Figure~\ref{fig:pss-density-sweep}.

\subsection{Three memory circuits at a common training budget}

We now compare PSS with FSS optimized for each circuit (Table~\ref{tab:speed-ler}). Only the \emph{mean} fault count is matched, so differences in the tails can contribute. Even at $\bar K=8.36$ on the distance-five surface code, Figure~\ref{fig:pss-density-sweep} and Table~\ref{tab:speed-ler} use different PSS schedules. The independent sweep uses ten masks and a natural fraction of 0.20, whereas the benchmark uses nine masks and 0.05. The two comparisons therefore cannot be subtracted to isolate the effect of preserving the posterior.

Across circuits, FSS selects markedly different fault-count ranges: $K=8$--10 on $d=5$ surface, 78.1\% of its mass on $K=14$--21 on $d=7$ surface, and 86.2\% on $K=4$--8 on $d=7$ color (Appendix~F shows the full proportion and Spearman-correlation profiles).

\begin{figure}[!t]
\centering
\includegraphics[width=0.98\linewidth]{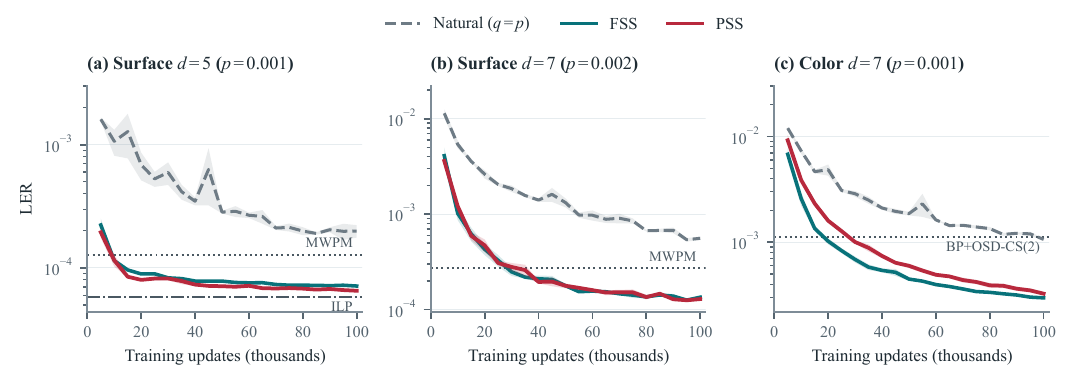}
\caption{(Color online) Four-seed 100k-update learning curves comparing natural training ($q=p$, dashed gray), FSS (solid teal), and PSS ($\epsilon=0.05$, solid crimson) across all three core benchmarks ($\pm 1$ SEM shading; 10k and 100k endpoints on 20M shared test shots). Horizontal dotted and dash-dot lines mark classical references (MWPM, single-history ILP, and tuned BP+OSD-CS(2)). In (a), PSS first reaches the natural 100k error rate at the 5k checkpoint. Panel (b) uses 2M shots for intermediate points except at 10k. Tuned fixed-noise baselines ($q=10p, 3p, 5p$) are reported in Table~\ref{tab:speed-ler} and Appendix~E, Figure~E1.}
\label{fig:code-main}
\end{figure}

Figure~\ref{fig:code-main} compares the learning curves of natural training, FSS, and PSS on each circuit. Table~\ref{tab:speed-ler} reports the errors at fixed update budgets and the first checkpoint at which each method reaches the natural 100k endpoint.

\begin{table}[!t]
\centering
\caption{Logical error rates (four-seed mean $\pm$ SEM on 20M shared shots) and first 5k post-search checkpoint reaching natural 100k LER or beating the classical reference (MWPM or tuned BP+OSD-CS(2); Never = no crossing through 100k). Intermediate $d=7$ surface checks use 2M shots except at 10k/100k. FSS uses a 560k-update search per circuit; PSS matches $\bar K$ without a second search. All stratified runs retained nonconstant predictions.}
\label{tab:speed-ler}
\scriptsize
\setlength{\tabcolsep}{3.6pt}
\begin{tabular}{@{}llcccc@{}}
\toprule
Benchmark (classical ref.) & Training dist. & 10k LER (\%) & 100k LER (\%) & To nat.\ 100k & To beat ref. \\
\midrule
\multirow{5}{*}{\shortstack[l]{Surface $d=5,\,p=0.001$\\(MWPM: 0.01273\%\\ILP: 0.00583\%)}}
  & $q=p$ (natural)      & $0.1068\pm 0.0254$ & $0.01992\pm 0.00232$ & 100k (1.0$\times$) & Never \\
  & $q=10p$ (fixed)      & $0.0128\pm 0.0013$ & $0.00715\pm 0.00004$ & 10k (10.0$\times$) & 15k   \\
  & $q=20p$ (high fixed) & $0.0384\pm 0.0084$ & $0.00794\pm 0.00008$ & 15k (6.7$\times$)  & 20k   \\
  & FSS                  & $\mathbf{0.0114\pm 0.0003}$ & $0.00712\pm 0.00005$ & 10k (10.0$\times$) & \textbf{10k} \\
  & \textbf{PSS}         & $0.0115\pm 0.0013$ & $\mathbf{0.00652\pm 0.00004}$ & \textbf{5k (20.0$\times$)} & \textbf{10k} \\
\midrule
\multirow{5}{*}{\shortstack[l]{Surface $d=7,\,p=0.002$\\(MWPM: 0.02747\%)}}
  & $q=p$ (natural)      & $0.5388\pm 0.0507$ & $0.05588\pm 0.00238$ & 100k (1.0$\times$) & Never \\
  & $q=3p$ (fixed)       & $0.1149\pm 0.0207$ & $0.01410\pm 0.00036$ & \textbf{20k (5.0$\times$)} & 35k   \\
  & $q=4p$ (high fixed)  & $4.759\pm 4.674$   & $4.705\pm 4.692$     & Never & Never \\
  & FSS                  & $\mathbf{0.1019\pm 0.0154}$ & $0.01349\pm 0.00007$ & \textbf{20k (5.0$\times$)} & \textbf{30k} \\
  & \textbf{PSS}         & $0.1210\pm 0.0139$ & $\mathbf{0.01290\pm 0.00039}$ & \textbf{20k (5.0$\times$)} & 35k \\
\midrule
\multirow{5}{*}{\shortstack[l]{Color $d=7,\,p=0.001$\\(BP+OSD-0: 0.2966\%\\BP+OSD-CS(2): 0.1129\%)}}
  & $q=p$ (natural)      & $0.7303\pm 0.0445$ & $0.1063\pm 0.0020$   & 100k (1.0$\times$) & 100k  \\
  & $q=5p$ (fixed)       & $0.2610\pm 0.0238$ & $0.0299\pm 0.0003$   & 25k (4.0$\times$)  & 25k   \\
  & $q=10p$ (high fixed) & $9.601\pm 2.822$   & $9.325\pm 3.098$     & Never & Never \\
  & \textbf{FSS}         & $\mathbf{0.2582\pm 0.0369}$ & $\mathbf{0.0298\pm 0.0006}$ & \textbf{20k (5.0$\times$)} & \textbf{20k} \\
  & PSS                  & $0.3869\pm 0.0253$ & $0.0326\pm 0.0012$   & 30k (3.3$\times$)  & 30k   \\
\bottomrule
\end{tabular}
\end{table}

After 100k updates, the two stratified methods reduce mean logical error by 64\%--77\% relative to natural training across the three circuits (Figure~\ref{fig:code-main}). For FSS the reductions are 64.3\% and 75.9\% on the surface codes and 72.0\% on the color code. Relative to MWPM, FSS reduces surface-code errors by 44.1\% and 50.9\%. The distance-five single-history ILP remains more accurate than either neural sampling scheme. On the color code, FSS reduces errors by 90.0\% relative to BP+OSD-0 and by 73.6\% relative to tuned BP+OSD-CS(2). The first checkpoints beating BP+OSD-0 occur at 10k for both $q=5p$ and FSS, 15k for PSS, and 30k for natural training.

\emph{Tuning a single noise rate.} Tuned fixed rates in Table~\ref{tab:speed-ler} ($10p$ on $d=5$ surface; $5p$ on $d=7$ color) nearly match FSS, but their safe window shifts sharply across circuits (Appendix~E, Figure~E1(b)). Surface $d=5$ approaches FSS at $7.5p$--$10p$ (paired $p$-value $0.39$ at $7.5p$), degrades to $1.12\times$ FSS at $20p$, and suffers 1/4 all-zero collapse at $25p$ ($204\times$ mean ratio). At the same $p=0.001$, the color code approaches FSS at $5p$--$6p$ (paired $p$-value $0.41$ at $6p$), but collapses on 3/4 seeds at $10p$ ($313\times$) and 4/4 at $15p, 20p$ (Appendix~B). On $d=7$ surface ($p=0.002$), $3p$ trails FSS by 4.6\% with $5\times$ larger SEM (paired $p$-value $0.17$), and 1/4 seeds collapse at $4p$ and $5p$ ($q=0.008, 0.010$; $349\times$ at $4p$), whereas all 12 FSS and 12 PSS runs remain nonconstant. Even identical $q=0.010$ shifts mean faults from $\bar K=8.5$ ($d=5$) to $24.0$ ($d=7$; Appendix~C).

\emph{Filtering, selection, and scope controls.} Supplementary ablations establish three boundaries: (i) post-hoc disagreement filtering cannot replace stratification: although dropping BP disagreements on color $10p$ cuts 4k LER from 10.59\% to 4.94\% (and a LeakyReLU head rescues collapsed seeds), dropping or flipping MWPM disagreements on $d=5$ surface at $15p$--$20p$ caps accuracy near MWPM (Appendices~B and~D); (ii) once FSS sets the strata, within-count guided replacement beats gradient baselines but adds no significant gain over unweighted BCE at 50k ($0.95\times10^{-6}$, 95\% CI $[-1.49,3.39]\times10^{-6}$) or 100k updates (Appendix~F); and (iii) the stratification advantage persists to 200k updates on the color code (FSS 0.02218\% vs.\ natural 0.05952\%, Figure~B2), narrows at higher noise ($d=5, p=0.005$: $-7.6\%$ vs.\ natural, $-33.3\%$ vs.\ MWPM, Figure~C1), and transfers zero-shot on $d=7$ surface from $p=0.002$ to $p=0.001$ ($-78.6\%$ vs.\ natural, $-60.5\%$ vs.\ native MWPM; truncated $p=0.0005$ bounds in Table~C1).

\emph{The cost of selecting a distribution.} With proportions fixed, FSS reaches the natural 100k endpoint in 10k--20k updates. On the distance-five surface code PSS reaches it in 5k, but selecting the mean through FSS costs another 560k updates per circuit, compared with about 80k for a four-point rate sweep. At this endpoint the distance-five savings per run offset the extra search only after about 96 runs (Appendix~F). This cost motivates choosing the density from a coverage requirement in Section~\ref{sec:design}.

\subsection{What the mask cutoff explains about the change in ranking}

Per million complete memory experiments, switching from FSS to PSS changes the mean number of logical errors from 71.2 to 65.2 on the distance-five surface code, from 134.9 to 129.0 on the distance-seven surface code, and from 297.6 to 325.9 on the color code (Appendix~E). The absolute gains on the two surface codes are nearly equal, but the variation across initializations differs.

\begin{figure}[!t]
\centering
\includegraphics[width=1.0\linewidth]{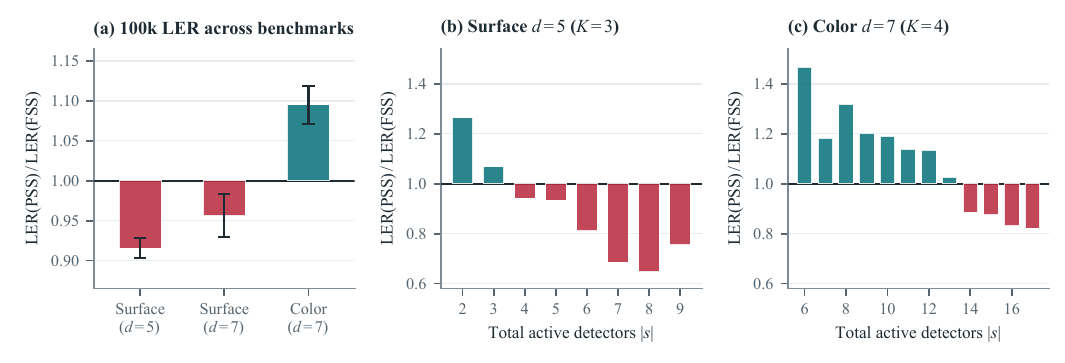}
\caption{(Color online) Mean-count-matched 100k comparison of PSS ($\epsilon=0.05$) vs.\ FSS on 20M test shots (four-seed means; crimson $<1.0$ favors PSS, teal $>1.0$ favors FSS). (a) Overall $\mathrm{LER}(\mathrm{PSS})/\mathrm{LER}(\mathrm{FSS})$ ($\pm 1$ SEM). (b, c) Fixed-$K$ error ratio vs.\ active detector count $|s|$ on $d=5$ surface ($K=3$) and $d=7$ color ($K=4$).}
\label{fig:pss-duality}
\end{figure}

On the distance-five surface code, all four seeds favor PSS (Figure~\ref{fig:pss-duality}(a)). Mean LER falls from $0.00712\%\pm0.00005\%$ to $0.00652\%\pm0.00004\%$ at 100k updates, an 8.43\% reduction (paired $p$-value $0.0071$, individual McNemar $z_{\mathrm M}$ from $+2.94$ to $+6.03$). Among shots with $K=2$, the mean number of errors per 20M test shots falls from 24.3 to 1.5 (93.8\%). PSS closes nearly half the gap to ILP ($0.00583\%$) and finishes 67.3\% below natural training and 48.8\% below MWPM. It reaches the natural 100k endpoint in 5k updates, a factor of 20 in updates after density selection. Figure~\ref{fig:bottleneck}(d) shows the natural baseline against the same classical references.

On the distance-seven surface code, three of four seeds favor PSS. The estimated 4.37\% reduction has weak support across seeds (paired $p$-value $0.206$). Mean LER is $0.01290\%\pm0.00039\%$ for PSS and $0.01349\%\pm0.00007\%$ for FSS. Three PSS runs make no errors at $K=2$. The PSS mean lies 76.9\% below natural training, 53.1\% below MWPM, and 8.5\% below fixed-noise training at $3p$.

On the distance-seven color code, all four seeds favor FSS. PSS gives $0.03259\%\pm0.00119\%$ compared with $0.02976\%\pm0.00055\%$ for FSS, a 9.54\% increase (paired $p$-value $0.0315$). PSS still reduces mean LER by 69.3\% relative to natural training and by 71.1\% relative to tuned BP+OSD-CS(2).

On $d=5$ surface, the net gap of $\sim 120$ fewer errors per 20M shots splits into 22.8 errors (19\%) from $K=2$ (despite its 93.8\% relative drop) and $\sim 81\%$ from higher counts; note that zero observed low-weight errors on sampled shots still differ from exhaustive certification~\cite{certified}.

Figure~\ref{fig:pss-duality}(b)--(c) reveals a common pattern behind the different overall rankings. At $K=3$ on the distance-five surface code, the ratio of PSS to FSS error rates is 1.27 and 1.07 at $|s|=2,3$, falling below unity for $|s|=4$--9 (0.94 down to 0.65). At $K=4$ on the color code, the ratio likewise favors FSS at $|s|=6$--12 (1.14--1.47) and PSS at $|s|=14$--17 (0.89 down to 0.82). The two crossovers look similar. The cutoff in Section~\ref{sec:access} gives them different interpretations.

On the distance-five surface code the forced window starts at six activations. At both $K=2$ and $K=3$, FSS and PSS therefore draw the same conditional distribution of records and labels within each count. Moreover, every corresponding syndrome has $k_*(s)\le3$. Even histories with many more faults cannot supply these records through the forced stream. Each occurs at just $5\%$ of its physical frequency under PSS. Neither the $K=3$ crossover nor the 93.8\% reduction in double-fault errors can arise from direct enrichment of those syndromes by the forced masks.

On the color code, $t_{\min}=4$. At $K=4$ a forced draw must activate four distinct detectors in the selected mask. Each of the four faults must contribute to a different masked detector. Any fault outside the mask groups or any cancellation within a group makes that history ineligible for the forced component. Here the selection rule can change the relative frequency of records even at fixed $K$. For a specific record the decisive test is whether any mask used in training has $T_A(s)=4$ with positive forced weight. A large $|s|$ alone cannot answer that question.

Surface-code mechanisms in this comparison activate 1--4 detectors (mean 2.08). On the color code the range is 1--8 (mean 3.19), with means of 2.45 and 3.27 for mechanisms with $y=1$ and $y=0$, respectively. Forcing high $T$ increases mean $|s|$ by 21\%--24\% at fixed $K=4$--8 on the color code. This shift establishes redistribution within fault counts. Determining $\alpha_s$ also requires knowing which active detectors share mechanisms. Increasing the natural fraction from 0.05 to 0.20 reduced the color-code LER for seed~0 from 0.03517\% to 0.03114\%, within 2.5\% of FSS (Appendix~E). Changing the natural fraction can also change the fault-count law. To isolate the effect of directing shots to particular records, one needs control over both the masks and their sampling frequencies.

\section{Choosing the sampling density from a coverage requirement}
\label{sec:design}

Reallocating shots among existing masks can reach underrepresented records (such as low-$|s|$ color-code syndromes in Figure~\ref{fig:pss-duality}(c)) only if some forced window admits them: a 4-fault target with $\alpha_s<4$ cannot enter any window starting at 4, whereas if $\alpha_s=4$, adding a 4-detector independent mask makes it eligible. Given a target set $\mathcal S$, draw budget $N$, and miss tolerance $\delta$, we now formulate a pre-training allocation that minimizes mean fault count subject to a coverage guarantee without fitting FSS (whereas Table~\ref{tab:speed-ler} evaluates the fixed schedules of Section~2.5).

\subsection{Minimum mean fault count for a coverage guarantee}

At a fixed noise rate, the exponent alone gives little guidance on how often to use each pair. Let $\ell_s$ be a positive lower bound on $P_p(s)$. A single known history $e_s$ producing $s$ gives $\ell_s=P_p(e_s)$ by Eq.~\eqref{eq:dem}. Summing the probabilities of distinct compatible histories tightens the bound. No logical labels or posterior estimates enter this calculation. For each pair define
\[
 \mathsf B_{sb}=\ell_s \Lambda_b(s),\qquad
 \mu_b=\epsilon\,\mathbb E_p K+(1-\epsilon)\mathbb E_p[K\mid T_A=t].
\]
The entry $\mathsf B_{sb}$ bounds the visit probability from below, and $\mu_b$ gives the exact mean fault count. Appendix~E gives both count probabilities and the generating function needed for $\mu_b$.

Write $\Delta_{\mathcal B}$ for the probability simplex over pairs and $M=|\mathcal S|$. For $N$ independent draws from a common mixture $x$, the probability of missing at least one target is at most $M[1-\min_s(\mathsf B x)_s]^N$. Hence one choice of density is
\[
 \tau=1-(\delta/M)^{1/N},\qquad
 \bar K_{\min}(\tau)=\min_{x\in\Delta_{\mathcal B}}\mu^\top x
 \quad\text{subject to}\quad (\mathsf B x)_s\ge\tau\quad(s\in\mathcal S).
\]
This linear program selects the lowest mean fault count satisfying the stated sufficient condition. A shorter budget raises the required visit probability. Infeasibility can reflect loose bounds on $P_p(s)$ or the conservatism of the simultaneous guarantee. Using the mean as the objective limits the weight of high fault counts through $\Pr(K\ge j)\le \bar K/j$ for $j>0$.

\emph{Near-necessity.} When $\ell_s=P_p(s)$ with maximum feasible common probability $\tau_*$, even an adaptive policy must obey $(1-\delta)/\tau_* \le N_*(p) \le \lceil \log(M/\delta)/\tau_* \rceil$ (averaging pair probabilities over time yields a static mixture with identical expected visits), so static design is optimal up to a logarithmic factor (Appendix~G extends this to partial probability bounds).

For $k_*(s)=k>0$, only $t=k$ can give a nonvanishing visit probability as $p\to0$. Lower counts leave a positive power of $p$, and higher counts exclude the target from the forced component.

\begin{proposition}[Density at low noise]
\label{prop:density}
Assume the hypotheses of Theorem~\ref{thm:exponent}, nonzero targets and a library including the natural pair. Use exact probabilities or fixed witness lists containing a minimum history for each target. For each represented $k$, let $\mathcal B_k$ contain the pairs forcing $t=k$. Define
\[
 c_{sb}=\lim_{p\to0}\frac{\ell_s I_b(s)}{\rho_b},
 \qquad
 \zeta_k=\min_{y\ge0}\left\{\sum_{b\in\mathcal B_k}y_b:
 \sum_{b\in\mathcal B_k}c_{sb}y_b\ge1
 \ \text{for every target with } k_*(s)=k\right\}.
\]
Set $\zeta_k=\infty$ if this is impossible. For fixed $\tau>0$, if $\tau\sum_k \zeta_k<1-\epsilon$, then
\[
 \lim_{p\to0}\bar K_{\min}(\tau)=\tau\sum_k k \zeta_k .
\]
If $\tau\sum_k \zeta_k>1-\epsilon$, the program is infeasible for all sufficiently small $p$.
\end{proposition}

For nonzero targets only the matching count $t=k$ survives in the low-noise limit, decoupling constraints by $k$ (Appendix~G; for a single target, $1/\zeta_k$ is the largest limiting hit probability per forced draw). When physical margins are known on a small target set, Appendix~G also formulates a companion linear program that minimizes the wrong-decision excess-loss transfer coefficient at fixed mean fault budget.

\subsection{Adapting masks to the records already seen}

For a single nonzero target, whenever $\sum_i u_i/(1-u_i)\le 1$, selecting an independent set of active detectors maximizing $\sum_{i\in A}(-\log u_i)$ and forcing all of them to fire maximizes the visit probability over all masks and positive counts (Appendix~G).

After $i$ draws, let $U_i$ contain the targets still unseen. While $U_i$ is nonempty, replace the separate constraints in the density program by one constraint on the next mixture $x_i$,
\[
 \frac{1}{|U_i|}\sum_{s\in U_i}(\mathsf B x_i)_s\ge\tau .
\]
Minimize the mean fault count, draw a shot and remove its syndrome from $U_i$ if present. After all targets have appeared, drop the constraint.

\begin{proposition}[Adaptive coverage]
\label{prop:adaptive}
For the visit criterion, if the static program is feasible, the adaptive rule misses at least one target after $N$ draws with probability at most $\delta$. At every step its conditional mean fault count is at most $\bar K_{\min}(\tau)$. Some optimal solution at each step uses at most two mask and count pairs.
\end{proposition}

Proof, repeated-visit extensions, and a two-detector example appear in Appendix~G. As a numerical check on the benchmark DEMs ($\epsilon=0.05$, $\delta=0.05$, $N=25.6\times 10^6$; Appendix~G, Table~G1), augmenting the $d=5$ surface-code library with target-adapted maximum-weight independent-set masks over $M=20$ distinct $K=3$ logical-flip syndromes boosts $\tau_*$ by a factor of $1.7\times 10^5$ (cutting the certified draw budget from $9.18\times 10^{11}$ to $5.34\times 10^6$) and solves the LP at $\bar K_{\min}(\tau)=1.335$; across 2,000 simulated trials, Proposition~\ref{prop:adaptive}'s two-pair adaptive rule further reduces realized mean fault count to $\bar K=0.938$. On $M=20$ low-weight ($|s|\le 12$) $K=4$ color-code syndromes, 7/20 have $\alpha_s=3<4$ and remain structurally blocked from $T\ge 4$, whereas adding target-adapted 4-detector masks recovers 13/13 forced hits on the $\alpha_s=4$ subset and raises $\tau_*$ by a factor of $4.9\times 10^5$.

\section{Discussion and outlook}

For a given syndrome, a decoder needs both the correct balance of logical labels and enough examples to learn that balance. In Table~\ref{tab:records}, matching every fault count fails the first test for detector~2. Preserving the posterior passes that test for detector~5, yet all 32 networks trained with partial coverage choose the less probable label. The cost of supplying examples of a prescribed syndrome separates into two contributions to the low-noise exponent,
\[
 k_*(s)-\gamma_s
 =\underbrace{k_*(s)-\alpha_s}_{\text{limit of disjoint masks}}
 +\underbrace{\alpha_s-\gamma_s}_{\text{loss from the chosen masks and counts}} .
\]
The second term measures what is lost by restricting the masks and counts. Enlarging the library can recover it. The first term persists even with all disjoint masks of the original detectors. Both terms concern a fixed circuit, and their associated sampling costs can grow with code distance.

This decomposition also clarifies Figures~\ref{fig:pss-density-sweep} and~\ref{fig:pss-duality}. On $d=5$ surface, PSS cuts double-fault errors even though its forced stream cannot generate them, pointing to either cross-record transfer or FSS posterior shift; on the color code, forced draws already redistribute four-fault records. For soft-output decoders feeding an outer code, Figure~\ref{fig:pss-density-sweep} shows that hard-decision LER alone can miss large NLL gains (e.g., at $\bar K=4$), motivating direct calibration and outer-decoder tests.

Finally, while binary parity combinations can remove shared faults (Corollary~\ref{cor:rank}), exact sampling over $r$ overlapping checks generally requires $O(m 2^r)$ table entries (Appendix~H). Designing local check partitions that preserve $k_*(s)$ with polynomial state space, as well as extending exact conditional sampling to leakage and correlated noise, remains an open direction for large quantum LDPC codes.

\section*{Acknowledgements}
This work was supported by the National Natural Science Foundation of China under grant no.~12404568. We thank Yingfei Gu for helpful discussions and suggestions. During the preparation of this manuscript, the authors used AI-assisted coding and writing tools to help organize experimental records, refine plotting scripts, prepare explanatory diagrams, and revise the presentation and interpretation of the results. The authors take responsibility for the content of the manuscript.

\section*{Data and code availability}
The numerical results supporting the comparisons are reported in Table~\ref{tab:speed-ler} and Appendix Tables~C1, E1, E2, and~G1. The accompanying \texttt{verify\_distance3.py} and \texttt{verify\_coverage\_lp.py} reproduce the distance-three population example (Appendix~E) and Section~4 coverage LP checks (Appendix~G). The designated repository for the simulation and training code, model checkpoints, and evaluation data is \url{https://github.com/nzy1997/qec-stratified-training}. The associated distance-five surface-code benchmark is hosted by MirrorQ at \url{https://bench.qudeleap.com/benchmark/qec-decoder}.

\clearpage
\appendix
\numberwithin{equation}{section}
\numberwithin{figure}{section}
\numberwithin{table}{section}
\renewcommand{\theequation}{\Alph{section}\arabic{equation}}
\renewcommand{\thefigure}{\Alph{section}\arabic{figure}}
\renewcommand{\thetable}{\Alph{section}\arabic{table}}
\renewcommand{\theHequation}{\Alph{section}.\arabic{equation}}
\renewcommand{\theHfigure}{\Alph{section}.\arabic{figure}}
\renewcommand{\theHtable}{\Alph{section}.\arabic{table}}
\renewcommand{\thesection}{Appendix \Alph{section}}
\makeatletter
\renewcommand{\@seccntformat}[1]{\csname the#1\endcsname.\quad}
\makeatother

\section{Implementation details, proportion-search records, and 100k per-\texorpdfstring{$K$}{K} error decomposition}

\paragraph{Implementation and reproducibility specifications.}
All noisy circuits are generated via Stim~1.16.0 (\texttt{surface\_code:\allowbreak rotated\_memory\_z} and \texttt{color\_code:\allowbreak memory\_xyz}) with uniform depolarizing and flip noise $p$. Detector error models (DEMs) for exact fault-count sampling and conflict cost scoring keep error mechanisms unsplit (with \texttt{decompose\_\allowbreak errors} and \texttt{approximate\_\allowbreak disjoint\_\allowbreak errors} disabled, and \texttt{flatten\_\allowbreak loops} enabled on the $d=7$ surface code), whereas MWPM (\texttt{pymatching}~2.4.0) compiles decomposed DEMs (\texttt{decompose\_\allowbreak errors} enabled). To draw exact independent histories from $P_p(e\mid K=k)$ without rejection sampling, we precompute a binary-tree dynamic program over all $m$ Bernoulli mechanisms: bottom-up log-space convolutions store exact count-allocation masses up to $K_{\max}$, and top-down binary searches over node CDFs partition $K$ down to individual fault mechanisms in FP64 precision.

For FSS (RegMix) kernel regression, we fit a Gaussian RBF kernel $k(w,w')=\exp(-\|w-w'\|_2^2/(2\sigma^2))$ with bandwidth $\sigma$ set to the median pairwise Euclidean distance among the 28 proposals, ridge penalty $\lambda=0.1$, and target $\ln(\LER_{\mathrm{dev}}+0.5/N_{\mathrm{dev}})$. We score 32,000 candidate proportion vectors (14,000 Dirichlet($0.18$) convex combinations of the 28 proposals, 12,000 global Dirichlet draws across concentrations $\{0.22, 0.6, 2.0, 6.0\}$, and 6,000 local interpolations combining the top six proposals with global draws using coefficients in $[0.07, 0.65]$), retain candidates whose minimum total-variation distance to the 28 measured proposals lies in $[0.025, r_{0.9}]$ ($r_{0.9}$: 90th-percentile nearest-neighbor TV distance among the 28 proposals), and average the top 50 predictions. For DoReMi ($G=14$), proxy stratum proportions update each minibatch via $\xi \leftarrow 0.999\,\mathrm{softmax}(\ln\xi + \eta\bar\Delta) + 0.001/G$ with step size $\eta=0.1$ and clipped stratum-mean excess loss $\bar\Delta_k=\max(\ell_k-\ell_k^{\mathrm{ref}}, 0)$. For 3D-CNN inputs, an injective affine mapping places Stim 3D detector coordinates $(x,y,t)$ onto sorted unique grid axes; surface-code event channels separate $X$ and $Z$ ancillas from the first-round Hadamard layer, while color-code channels encode temporal stabilizer cycle phase $t\bmod 3$, concatenated with binary validity masks and normalized $(t,y,x)$ coordinates. All $3\times 3\times 3$ convolutions use stride~1, padding~1, and enabled bias parameters. Specifically, surface-code inputs have shape $7\times 6\times 6\times 6$ at $d=5$ (670,593 parameters) and $7\times 8\times 8\times 8$ at $d=7$ (1,276,801 parameters), and color-code inputs have shape $9\times 7\times 9\times 6$ (1,004,097 parameters). For the 50k within-stratum comparisons in Appendix~F, paired confidence intervals combine seed and shared-shot variance via Satterthwaite degrees of freedom, using Bonferroni simultaneous 95\% CIs for the three primary comparisons against Focal Loss, Val.\ gradient, and Output LESS; paired 90k--100k ablations report McNemar's normal-approximation statistic $z_{\mathrm{M}}$ over discordant test shots (negative values denote higher error than unweighted BCE).

For the $d=7$ color-code classical reference, Stim's non-CSS cyclic-XYZ memory circuit does not separate into CSS $X/Z$ color subgraphs as required by Chromobius. Alongside zero-order BP+OSD-0 (parallel product-sum, 50 iterations, 0.2966\% LER, 59,324 errors on the locked 20M test set), an independent 250k-shot sweep over parallel product-sum and min-sum BP+OSD and BP+LSD configurations (\texttt{ldpc}~2.4.1) selected min-sum BP (20 iterations, scaling factor $0.75$) with order-2 combination-sweep OSD (BP+OSD-CS(2)), which achieves 0.1129\% LER (22,585 errors) on the exact same 20M locked test set.

\begin{figure}[!htbp]
\centering
\includegraphics[width=0.86\linewidth]{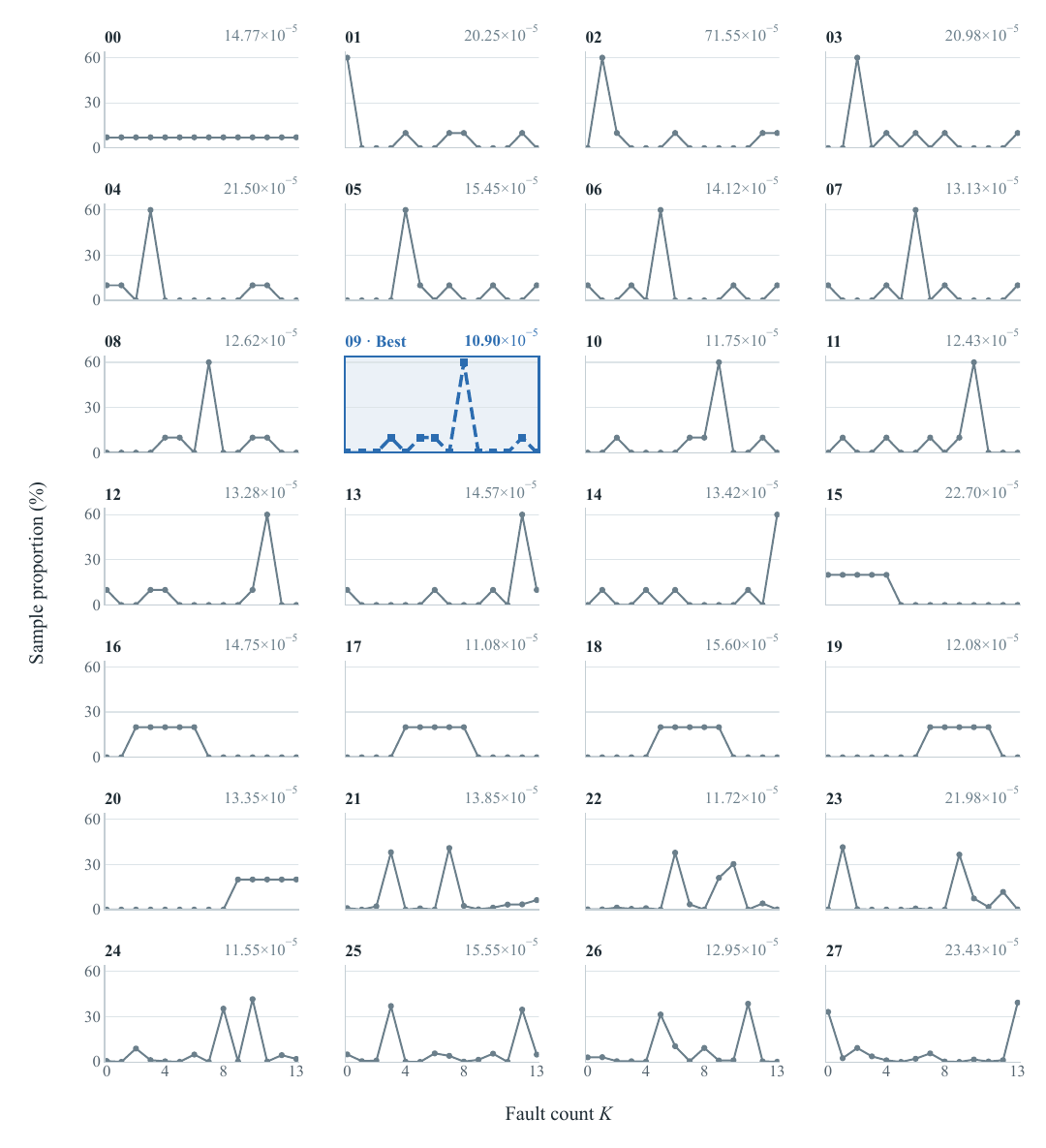}
\caption{(Color online) The 28 surface-code fault-count proportion proposals. Each panel reports the two-seed mean 10k-update LER on the 2-million-shot development set, with the selected candidate (09) highlighted.}
\label{fig:sweep}
\end{figure}

\paragraph{Proportion-search records and per-\texorpdfstring{$K$}{K} decomposition.}
Figure~\ref{fig:sweep} displays all 28 fault-count proportion proposals evaluated during the distance-five surface-code direct sweep (Appendix~F) together with their two-seed mean 10k-update LER on the 2-million-shot target development set. The highlighted panel (candidate 09) is the empirically selected proposal, whereas the worst outlier (candidate 02, $71.55\times 10^{-5}$) concentrates 60\% of training proportion on the correctable $K=1$ stratum. The same 28 short-run observations are reused by the Gaussian-kernel FSS (RegMix) model.

\begin{figure}[!htbp]
\centering
\includegraphics[width=0.84\linewidth]{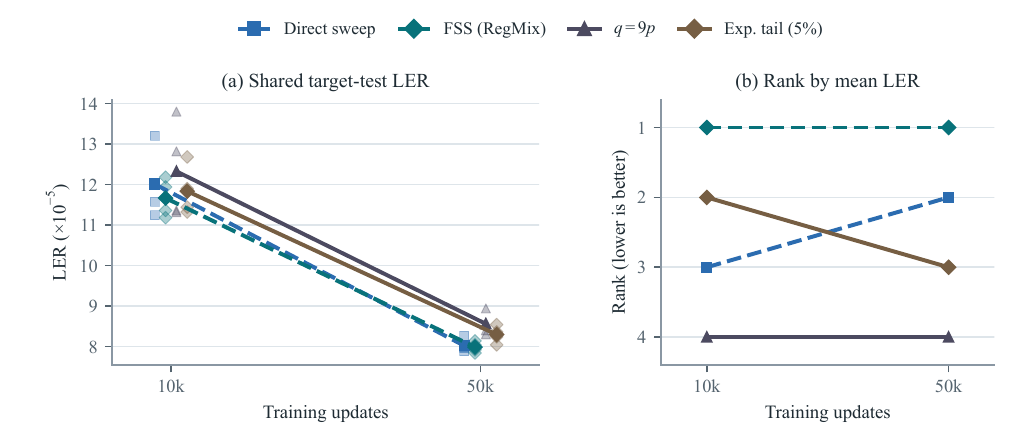}
\caption{(Color online) Earlier paired four-distribution cohort at 10k and 50k updates (four paired seeds, 5 million shared target-noise test shots), comparing direct sweep, FSS (RegMix), $q=9p$, and a historical exponential-tail distribution (Exp.\ tail 5\%). (a) Individual seeds (faint markers) and means; (b) rank by mean LER. Analyzed separately from the main fresh-sample curves.}
\label{fig:short-long}
\end{figure}

Figure~\ref{fig:short-long} tracks an earlier independent four-distribution paired cohort at 10k and 50k updates on 5 million shared target-noise test shots, comparing direct sweep, FSS (RegMix), $q=9p$, and a historical exponential-tail stratified distribution (5\% tail decay). FSS maintains the lowest mean LER at both checkpoints, while the gap between direct sweep and FSS narrows from $3.45\times 10^{-6}$ to $0.35\times 10^{-6}$. Short 10k runs reliably screen out weak proposals, whereas fine ranking among top proposals still requires independent target-horizon verification.

\begin{figure}[!htbp]
\centering
\includegraphics[width=0.96\linewidth]{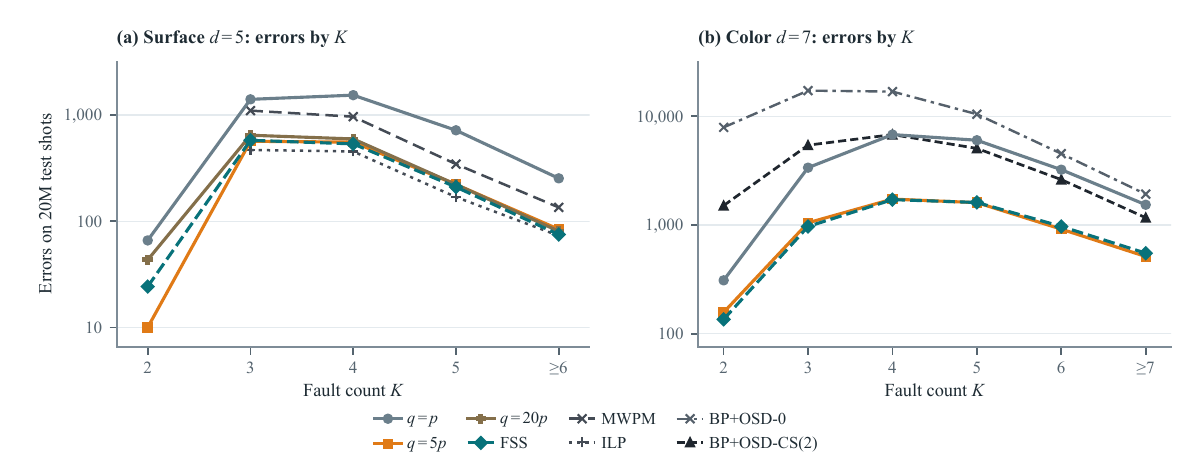}
\caption{(Color online) Per-$K$ mean error decomposition at 100k updates across both code families ($p=0.001$, 20 million shared test shots, four-seed means). (a) Surface code ($d=5$); MWPM and ILP make zero errors at $K=2$. (b) Color code ($d=7$) alongside the BP+OSD-0 and tuned BP+OSD-CS(2) classical references.}
\label{fig:per-k-errors}
\end{figure}

Figure~\ref{fig:per-k-errors} provides the 100k-update per-$K$ mean error decomposition across both code families ($p=0.001$, 20 million shared test shots, four-seed means) discussed in Appendix~F. Raising fixed training noise suppresses high-order errors, but it increases neural errors on the sampled $K=2$ surface-code stratum where MWPM and ILP make zero errors. By contrast, FSS stays lowest or tied-lowest across the dominant error strata of both codes.

\clearpage
\section{High-noise optimization collapse diagnostics and 200k continuation on the color code}

We ran distributional, gradient, and single-factor paired diagnostics at $q=10p$, $q=15p$, and $q=20p$ to investigate the 3/4-seed color-code collapse at $q=10p$ (Main Text, Section~3.2). As fixed training noise rises, the mean fault count climbs from 7.09 at $q=5p$ to 14.11 ($q=10p$), 21.07 ($q=15p$), and 27.96 ($q=20p$). Meanwhile, the exact DEM probability of $K\le 5$ drops from 28.8\% to 0.487\%, 0.00271\%, and $9.08\times 10^{-6}\%$, compared with 99.66\% in the target test set (empirical audit estimates are 29.1\% and 0.58\% in Appendix~D). At 100k updates, only one $q=10p$ seed converges (0.03235\% LER). The other three $q=10p$ seeds and all seeds at $q=15p, 20p$ collapse to constant all-zero outputs, matching the 12.42\% logical-1 base rate.

Re-auditing fault histories and direct circuit sampling ruled out data or evaluation bugs. Collapsed checkpoints show area under the receiver operating characteristic curve (AUROC) $\approx 0.50$ on both target and training distributions, even though convolutional trunk activations still vary with input. Gradient audits show that pre-activations of the 64-unit classifier hidden layer fall entirely into GELU's negative saturation region. This drives the hidden-layer weight gradient $L_2$ norm below $2\times 10^{-9}$ (versus $\sim 0.06$ in healthy $q=5p$ runs) and halts backpropagation.

\begin{figure}[!htbp]
\centering
\includegraphics[width=0.86\linewidth]{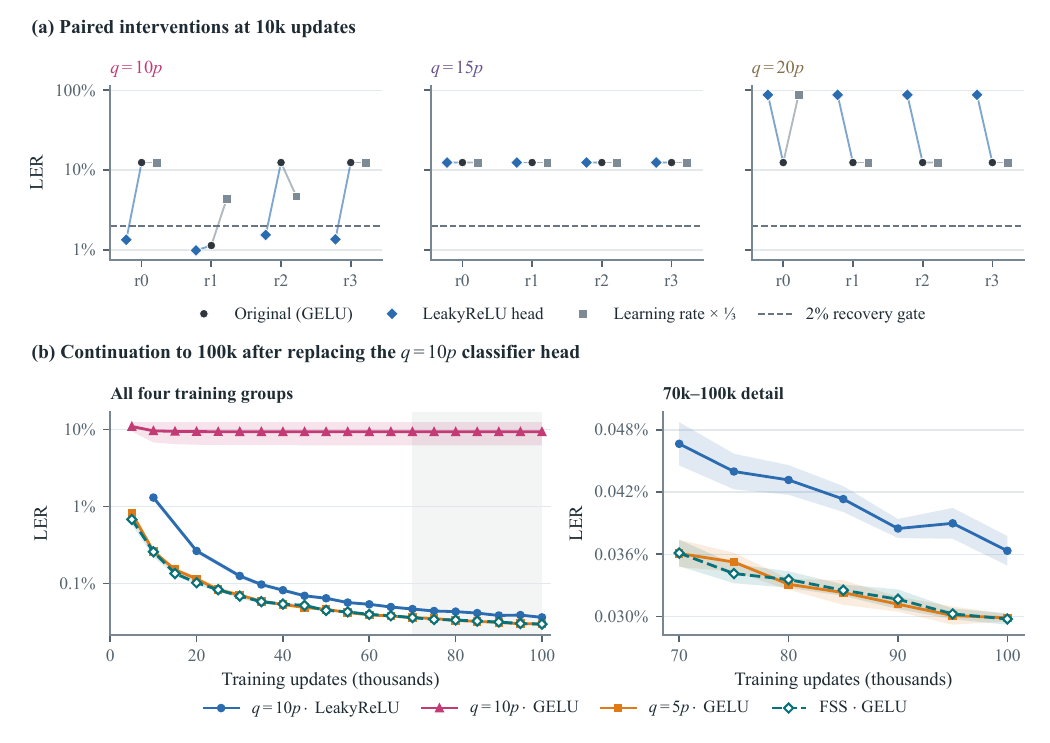}
\caption{(Color online) Paired classifier-head and learning-rate interventions and 100k continuation on the distance-seven color code (20 million shared test shots). (a) Single-factor paired interventions at 10k updates for $q=10p$, $q=15p$, and $q=20p$; lines connect matched seeds and the dashed line marks the 2\% recovery threshold. (b) Continuation to 100k updates for $q=10p$ with a LeakyReLU head (left: full log-scale curves with shaded 70k--100k zoom window; right: 70k--100k zoom) compared against original $q=10p$, $q=5p$, and FSS.}
\label{fig:color-diag}
\end{figure}

We next reused the exact four seeds and batch streams from update 0 across $q=10p, 15p, 20p$ under two isolated interventions: replacing the classifier-head GELU with LeakyReLU (negative slope $0.01$)~\cite{leakyrelu}, or scaling the learning-rate schedule by $1/3$. Figure~\ref{fig:color-diag}(a) scores all 36 runs at 10k updates against a 2\% recovery threshold. At $q=10p$, LeakyReLU rescues all three collapsed seeds (1.34\%--1.54\%, four-seed mean 1.3064\%), whereas scaling the learning rate rescues none (best failed seed 4.68\%). At $q=15p$ and $q=20p$, neither intervention learns discrimination (AUROC $\approx 0.50$). All $q=15p$ runs stay near 12.42\%; at $q=20p$, all four LeakyReLU seeds and scaled-LR seed~0 invert to constant all-one outputs (87.58\% LER), while the other three scaled-LR seeds stay at 12.42\%. Continuing $q=10p$ LeakyReLU to 100k updates lowers LER monotonically (1.3064\%, 0.2648\%, and 0.1255\% at 10k, 20k, and 30k), yet all seeds trail $q=5p$ and FSS over 70k--100k (Figure~\ref{fig:color-diag}(b)). Their 100k mean reaches 0.03634\%, with all four paired differences strictly positive: $+6.47\times 10^{-5}$ over $q=5p$ (0.02987\%, 95\% CI $[2.32, 10.62]\times 10^{-5}$) and $+6.58\times 10^{-5}$ over FSS (0.02976\%, $[2.61, 10.56]\times 10^{-5}$). Combining LeakyReLU with 4k-update conflict dropping on $q=10p$ (Appendix~D) lowers the two-seed mean only from 4.937\% to 4.661\%.

\begin{figure}[!htbp]
\centering
\includegraphics[width=0.66\linewidth]{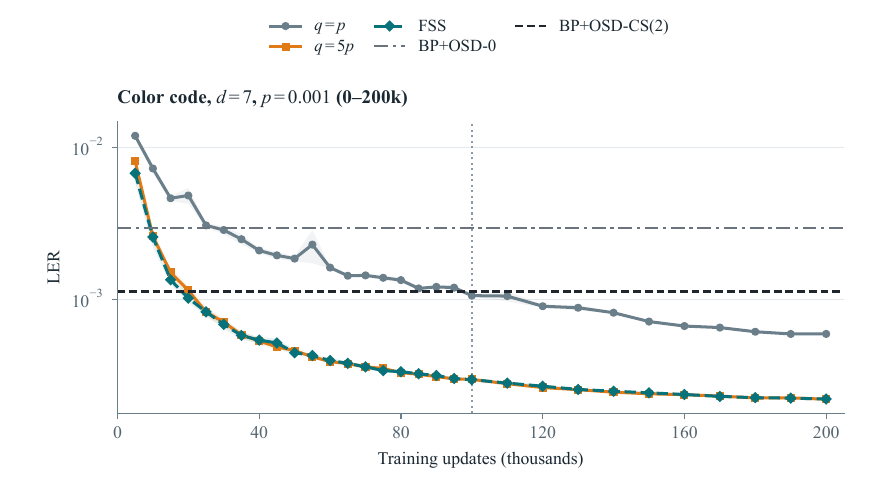}
\caption{(Color online) Seamless continuation of the distance-seven color code ($p=0.001$) from 100k to 200k updates to complete the 200k cosine learning-rate schedule (four paired seeds, 20 million shared test shots). Log-scale learning curves show four-seed means with $\pm 1$ standard-error shading; the vertical dotted line marks the 100k continuation handoff, while the horizontal dash-dot and dashed lines mark BP+OSD-0 (0.2966\%) and tuned BP+OSD-CS(2) (0.1129\%).}
\label{fig:color-200k}
\end{figure}

At 100k updates, the color-code curves in Main Text Figure~5(c) are halfway through their 200k cosine schedule (learning rate $1.66\times 10^{-4}$ vs.\ final $3\times 10^{-5}$). We resumed all four paired seeds of $q=p$, $q=5p$, and FSS from archived 100k checkpoints and optimizer states to 200k updates without resetting schedules or sampling proportions. Every 10k updates we scored all 120 new checkpoints on the same 20M test set (Figure~\ref{fig:color-200k}). Across 170k--200k, all three curves plateau cleanly. FSS drops from 0.02976\% to $0.02218\% \pm 0.00033\%$ ($-25.5\%$ further drop; $-92.5\%$ below BP+OSD-0 and $-80.4\%$ below tuned BP+OSD-CS(2)), moving only 3.9\% over 170k--200k ($22.49 \to 22.18\times 10^{-5}$ over 190k--200k). Similarly, $q=5p$ reaches $0.02214\% \pm 0.00029\%$ ($-25.9\%$ further drop; 4.6\% over 170k--200k). At 200k, the paired difference ($q=5p - \text{FSS}$) is $-0.05 \pm 0.24\times 10^{-5}$ (95\% CI $[-0.81, +0.72]\times 10^{-5}$), remaining statistically indistinguishable. FSS stays slightly lower on core strata $K=2, 3$ (85.5 and 681.2 mean errors vs.\ 88.8 and 718.8 for $q=5p$). Natural training $q=p$ flattens at $0.05952\% \pm 0.00096\%$ ($59.48 \to 59.52\times 10^{-5}$ over 190k--200k), still $2.68\times$ FSS's 200k endpoint (paired reduction $+37.33 \pm 1.05\times 10^{-5}$, 95\% CI $[+33.99, +40.68]\times 10^{-5}$, $-62.7\%$) and behind FSS at 40k updates (0.05418\%). The advantage over natural training persists through 200k updates. This continuation covers FSS and the two fixed rates only.

\clearpage
\section{Noise-regime boundaries: high-noise check (\texorpdfstring{$d=5, p=0.005$}{d=5, p=0.005}), distance-seven distribution shift, and low-\texorpdfstring{$p$}{p} zero-shot generalization}

\begin{figure}[!htbp]
\centering
\includegraphics[width=0.98\linewidth]{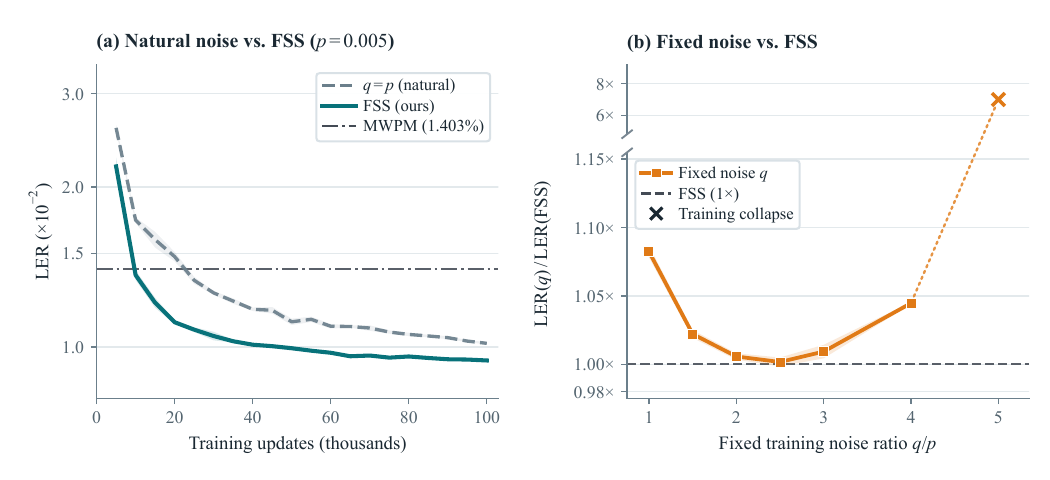}
\caption{(Color online) Higher-noise boundary validation on the distance-five rotated surface code at $p=0.005$ (four paired seeds, 100k endpoints on 20 million shared test shots). (a) Log-scale learning curves (scored every 5k updates on the first 1M shots) comparing natural training ($q=p$, dashed gray) and native FSS (solid teal) against the MWPM reference (1.403\%, dash-dot line). (b) Converged 100k LER ratio $\mathrm{LER}(q)/\mathrm{LER}(\mathrm{FSS})$ across $q=1p\text{--}4p$ with $\pm 1$ SEM shading and the broken-axis upper strip marking training-collapse onset at $q=5p$ ($q=0.025$, $7.0\times$ FSS, 1/4 all-zero collapse).}
\label{fig:p005-boundary}
\end{figure}

To test the upper-noise boundary where natural sampling no longer lacks multi-fault events, we evaluated the $d=5$ surface code at $p=0.005$ under the same 100k-update, four-seed, 20M-shot protocol (Figure~\ref{fig:p005-boundary}). Intermediate 5k checkpoints score the first 1M shots, and native 28-proposal FSS uses one 10k search seed on a 1M development set. At $p=0.005$, natural shots already average $\bar K\approx 4.27$ faults ($92.8\%$ with $K\ge 2$ and $80.1\%$ with $K\ge 3$), which caps oversampling headroom. Even so, FSS remains the fastest and most accurate training distribution. It is the only method to beat MWPM (1.403\%) by 10k updates (1.366\% vs.\ 1.733\% for $q=p$ and 1.453\% for $q=2p$) and matches the 100k natural endpoint in 40k updates ($2.5\times$ speedup). At 100k updates, FSS finishes at 0.936\% ($-7.6\%$ below natural training at 1.013\%, $-33.3\%$ below MWPM, 0/4 collapse). Sweeping fixed noise across $q=1p, 1.5p, 2p, 2.5p, 3p, 4p$ yields a shallow valley at $q=2p\text{--}2.5p$ (0.938\%--0.941\%, $1.002\text{--}1.005\times$ FSS) that climbs at $3p$ (0.945\%) and $4p$ (0.978\%) (Figure~\ref{fig:p005-boundary}(b)). By $q=5p$ ($q=0.025$), 1/4 seeds collapse to all-zero (22.98\%, four-seed mean 6.590\%). Even replacing the collapsed seed with an independent converged seed leaves 1.125\%, which is 11.1\% worse than natural training. Higher physical noise therefore compresses the natural-sampling gap while still narrowing the fixed-noise range with no observed collapse.

\begin{figure}[!htbp]
\centering
\includegraphics[width=0.68\linewidth]{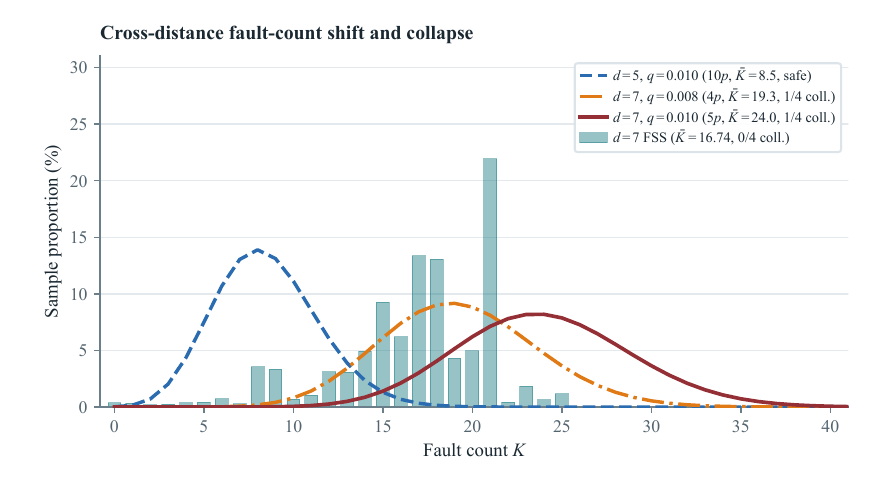}
\caption{(Color online) Fault-count distribution shift across rotated surface-code distances. Fixed noise $q=0.010$ moves from stable training at $d=5$ ($\bar K=8.5$, dashed blue) into the heavy-tail collapse regime at $d=7$ ($\bar K=24.0$, solid crimson; already collapsing at $q=0.008$, $\bar K=19.3$, dash-dot orange). By contrast, $d=7$ FSS (teal bars, $\bar K=16.74$) remains bounded with zero collapse.}
\label{fig:d7-scaling}
\end{figure}

Figure~\ref{fig:d7-scaling} supplements the distance-seven, 7-round rotated surface-code ($d=7, p=0.002$) FSS correlation profile (Appendix~F, Figure~\ref{fig:regmix-mech}(b)) by showing the fault counts associated with collapse at $q=4p$ ($q=0.008$) and $q=5p$ ($q=0.010$) on $d=7$. Scaling spacetime volume $2.8\times$ from $d=5$ ($n_{\mathrm{det}}=120$) to $d=7$ ($n_{\mathrm{det}}=336$) pushes the Poisson-binomial marginal from the safe $d=5$ optimum ($q=0.010$, $\bar K=8.5$) into larger upper-tail probabilities. At $d=7$, $q=0.008$ ($\bar K=19.3$) and $q=0.010$ ($\bar K=24.0$) extend to $K\approx 35\text{--}40$ and trigger 1/4 permanent all-zero collapse. By contrast, $d=7$ FSS remains bounded ($\bar K=16.74$, $K\le 25$, zero collapse), consistent with the local overlap hypothesis discussed in Appendix~F.

\paragraph{Low-noise zero-shot generalization ($d=7$: $p=0.002 \to 0.001, 0.0005$).}
The distance-seven surface-code networks were trained at $p=0.002$. To understand transfer to lower noise, separate changes in the frequency of each fault count from changes in the histories within it. For a fixed circuit, let $r_j(p)=c_jp+O(p^2)$ with $c_j>0$ for the mechanisms considered. At fixed $K=k$, the common factor $\prod_j(1-r_j(p))$ cancels on conditioning, leaving a product of odds.
\begin{equation}
   P_p(e \mid K=k) \propto \prod_{j:\,e_j=1}\frac{r_j(p)}{1-r_j(p)} = p^k\Bigl(\prod_{j:\,e_j=1} c_j\Bigr)\bigl(1+O(p)\bigr).
   \label{eq:lowp-invariance}
\end{equation}
The factor $p^k$ cancels when the weights are normalized over histories of count $k$. The limiting conditional distribution thus depends on the coefficients $c_j$. This expansion holds at fixed $k$ and circuit size. Across all $m=5{,}471$ DEM mechanisms of the $d=7$ rotated surface code, lowering $p$ from $0.002$ to $0.001$ shifts $P_p(e\mid K=1)$ by a total variation distance of only $6.90\times 10^{-5}$ (maximum single-mechanism probability ratio $1.000236$). Even a fourfold reduction from $0.002$ to $0.0005$ shifts $P_p(e\mid K=1)$ by only $1.04\times 10^{-4}$ (maximum ratio $1.000353$). For a fixed decoder, the change in conditional error probability is bounded by the total variation distance at the corresponding count. The single-fault distances alone give no direct estimate of the error in the multi-fault strata. For example, $4(6.90\times10^{-5})=2.76\times10^{-4}$ bounds the distance for four independent single-fault draws. Recovering $K=4$ requires conditioning on distinct mechanisms. Writing $\epsilon_k(\theta; p') \equiv \Pr_{P_{p'}(\cdot\mid K=k)}\{\widehat{y}_\theta(s)\ne y\}$, we obtain an exact decomposition followed by an approximation that reuses the original conditional rates.
\begin{equation}
   \LER_{p'}(\theta) = \sum_{k=0}^{m} P_{p'}(K=k)\,\epsilon_k(\theta; p') \approx \sum_{k=0}^{m} P_{p'}(K=k)\,\epsilon_k(\theta; p).
   \label{eq:lowp-reweight}
\end{equation}
As $p'$ decreases, the $K\in\{4,5\}$ share of native MWPM errors climbs from $4.8\%$ at $p=0.002$ to $32.8\%$ at $p=0.001$ (direct 10M Monte Carlo) and $67.4\%$ at $p=0.0005$ (within the evaluated strata using exact $P_{p'}(K)$).

The stratified estimates below use fresh conditional draws at the evaluation rate and thus avoid the approximation in the second step of Eq.~\eqref{eq:lowp-reweight}. Table~\ref{tab:d7-lowp-transfer} verifies this zero-shot transfer directly on the archived 100k-update, four-seed $d=7$ checkpoints trained at $p=0.002$ without any fine-tuning. At $p'=0.001$, direct unbiased 10M-shot Monte Carlo (9.12M non-zero syndromes) confirms large, statistically significant gains for FSS over both natural $q=p$ training (paired 95\% CI $[1.89, 3.41]\times 10^{-5}$, paired $p$-value $= 0.0016$) and native MWPM calibrated at $p'=0.001$ (183 errors; 95\% CI $[1.00, 1.22]\times 10^{-5}$, paired $p$-value $= 7.1\times 10^{-5}$). Independent stratified evaluation at $p'=0.001$ (exact $P_{0.001}(K)$ reweighting over $K=0\text{--}10$, 500k draws on $K=4,5$ and 200k on adjacent strata; omitted tail mass $4.67\times 10^{-5}$) gives a similar FSS estimate to direct Monte Carlo.

At $p'=0.0005$ we evaluate $3\le K\le8$ using exact stratum probabilities and fresh conditional draws. The sample includes 500k draws at $K=4$ and 800k at $K=3$. FSS makes no observed errors at $K=3$, and $K=4,5$ account for 73.3\% of its estimated error in the evaluated range. Within this range FSS improves on natural training and native MWPM (paired $p$-values $0.0068$ and $3.3\times10^{-4}$, respectively). At both transfer rates the paired comparisons with $q=3p$ give $p$-values of at least $0.45$.

For a comparison of FSS with native MWPM at $p'=0.0005$, let $D_{\rm out}$ denote the difference in their physical error contributions (FSS minus MWPM) from $K<3$ and $K>8$ combined. The full difference is the in-range difference plus $D_{\rm out}$. Using the rounded estimates in Table~\ref{tab:d7-lowp-transfer}, the in-range advantage would disappear at $D_{\rm out}=1.08\times10^{-6}-4.96\times10^{-7}=5.84\times10^{-7}$. This is a sensitivity threshold, separate from sampling uncertainty. The table supplies no estimate of $D_{\rm out}$, and its reported uncertainties apply to the evaluated strata alone.

The final row of Table~\ref{tab:d7-lowp-transfer} estimates a contribution to the full error rate. Neither $K<3$ nor $K>8$ enters that estimate. Code distance alone does not certify a learned decoder on the lower counts. The upper tail has probability $5.26\times10^{-6}$, exceeding the estimated FSS contribution of $4.96\times10^{-7}$. Its actual contribution depends on the conditional error there. The reported uncertainties exclude both omitted ranges, so this row alone cannot establish the ordering of the full error rates.

\begin{table}[!htbp]
\centering
\caption{Zero-shot low-noise generalization of archived 100k-update, four-seed $d=7$ rotated surface-code checkpoints trained at $p=0.002$ (no fine-tuning). Native MWPM is recalibrated to target $p'$ in every row and reported with binomial or stratified Monte Carlo $\pm 1$ SE; $q=p$ and $q=3p$ denote training noise $0.002$ and $0.006$. Boldface identifies FSS throughout. The final row uses $3\le K\le 8$. Stratified rows report truncated estimates and reweight independent target-$p'$ per-$K$ draws by exact $P_{p'}(K)$ (Eq.~\eqref{eq:lowp-reweight}).}
\label{tab:d7-lowp-transfer}
\scriptsize
\setlength{\tabcolsep}{2.8pt}
\begin{tabular}{@{}lcccccc@{}}
\toprule
Target $p'$ (eval.) & MWPM($p'$) & $q=p$ & $q=3p$ & \textbf{FSS} & vs.\ $q=p$ & vs.\ MWPM \\
\midrule
$0.002$ (20M MC, train)      & $2.75\pm 0.04\times 10^{-4}$ & $5.59\pm 0.24\times 10^{-4}$ & $1.41\pm 0.04\times 10^{-4}$ & $\mathbf{1.35\pm 0.01\times 10^{-4}}$ & $-75.9\%$ & $-50.9\%$ \\
$0.001$ (10M direct MC)      & $1.83\pm 0.14\times 10^{-5}$ & $3.38\pm 0.22\times 10^{-5}$ & $7.03\pm 0.14\times 10^{-6}$ & $\mathbf{7.23\pm 0.35\times 10^{-6}}$ & $-78.6\%$ & $-60.5\%$ \\
$0.001$ (strat., $K\le 10$)  & $1.38\pm 0.11\times 10^{-5}$ & $3.37\pm 0.21\times 10^{-5}$ & $7.64\pm 0.55\times 10^{-6}$ & $\mathbf{7.02\pm 0.38\times 10^{-6}}$ & $-79.2\%$ & $-49.3\%$ \\
$0.0005$ (strat., $K\le 8$)  & $1.08\pm 0.18\times 10^{-6}$ & $2.06\pm 0.23\times 10^{-6}$ & $5.44\pm 1.19\times 10^{-7}$ & $\mathbf{4.96\pm 0.31\times 10^{-7}}$ & $-75.9\%$ & $-54.0\%$ \\
\bottomrule
\end{tabular}
\end{table}

\clearpage
\section{High-noise disagreement filtering, solver specifications, and within-stratum data selection details}

\begin{figure}[!htbp]
\centering
\includegraphics[width=0.88\linewidth]{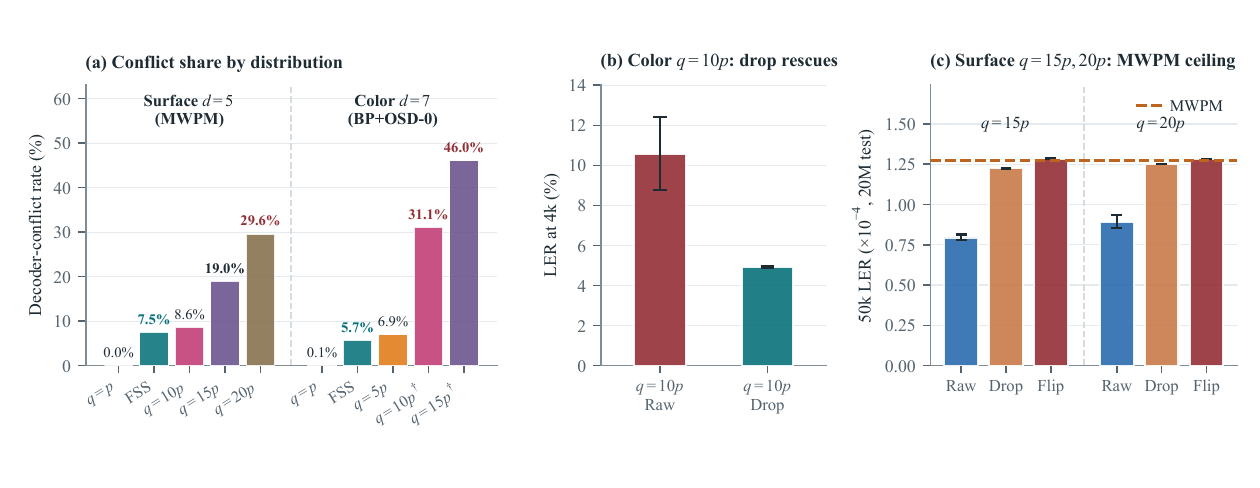}
\caption{(Color online) Decoder disagreements and filtering at elevated noise. (a) Distribution-level decoder-conflict rates ($d=5$ surface: MWPM; $d=7$ color: serial BP20+OSD-0); $\dagger$ marks fixed noise rates triggering all-zero collapse. (b) Short training intervention on color code $q=10p$ (two-seed means and SEMs, 4k updates, 20M test). Uncleaned $q=10p$ Raw averages 10.59\% (seed~0 collapsed at 12.42\%), whereas dropping the 34.2\% BP5 conflicts gives a mean LER of 4.94\% ($-53.4\%$) with $P(K\le 5)=0.73\%$. (c) Longer training intervention on surface code $q=15p, 20p$ (two-seed means and SEMs, 50k updates, 20M test; dashed line: MWPM at $1.273\times 10^{-4}$). On $q=20p$, early 10k LER drops from $5.09\times 10^{-4}$ to $1.46\times 10^{-4}$, yet by 50k updates post-hoc MWPM Drop or Flip plateaus near the MWPM reference level, well above uncleaned Raw streams.}
\label{fig:bad-sample}
\end{figure}

\begin{figure}[!htbp]
\centering
\includegraphics[width=0.84\linewidth]{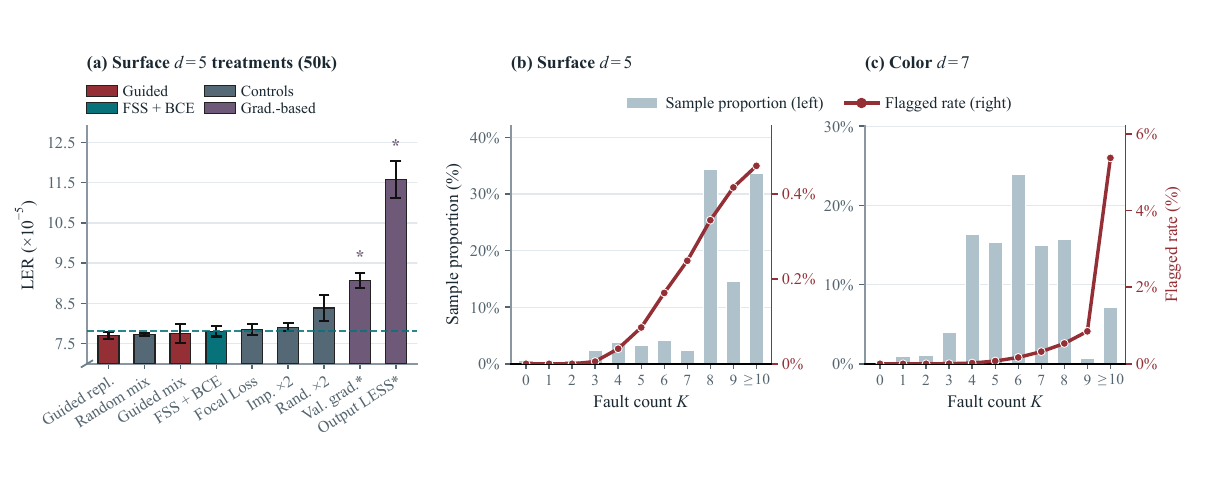}
\caption{(Color online) Within-stratum sample treatments on the fixed FSS distribution and per-$K$ conflict-flagged rates. (a) Absolute 50k LER across nine treatments on $d=5$ surface ($p=0.001$, 20M test shots, four-seed means and SEMs; vertical axis truncated at $7.0\times 10^{-5}$; dashed line: FSS + BCE at $7.81\times 10^{-5}$). Asterisks mark gradient baselines significantly worse than guided replacement ($7.71\times 10^{-5}$) under Bonferroni simultaneous 95\% paired intervals. (b) Surface code ($d=5, p=0.001$): FSS sample proportion (left bars) and online ILP-verified ($\Delta c > \ln 10$) flagged rate (right line; 0.35\% overall, 71,779/20.48M shots, $\le 0.09\%$ on $K=2\text{--}5$). (c) Color code ($d=7, p=0.001$): FSS sample proportion (left bars) and serial two-class BP ($\Delta c > 0$) flagged rate (right line; 0.57\% overall, 14,599/2.56M shots, $\le 0.07\%$ on $K=2\text{--}5$).}
\label{fig:sample-treatment}
\end{figure}

We compare simulated labels with MWPM on surface codes and BP+OSD-0 on the color code (Figures~\ref{fig:bad-sample} and~\ref{fig:sample-treatment}). We score individual fault histories by their cost relative to the fault-free history,
\begin{equation}
   c_p(e)=\sum_{j=1}^{m}e_j\ln\frac{1-r_j}{r_j}.
   \label{eq:cost}
\end{equation}
For a strong conflict, an opposite-label history must beat the same-label minimum or its certified lower bound by $\Delta c>\ln 10$ under Eq.~\eqref{eq:cost} (over ten times more probable than the best same-class history, while leaving class sums in Main Text Eq.~(3) undetermined). A feasible same-label BP solution gives an upper bound, so color-code flags remain heuristic. The filtering controls use two paired seeds each, with 4k updates at $10p$ on the color code and 50k at $15p,20p$ on the surface code.

As $K$ grows, more sampled histories disagree with a reference decoder. Such a disagreement can also occur when the reference decoder fails on a valid physical label. We therefore examine both disagreement rates and the effects of modifying the training stream (Figure~\ref{fig:bad-sample}).

Per-$K$ audits and distribution totals reveal two consistent patterns (Figure~\ref{fig:bad-sample}(a); full breakdown below). First, per-$K$ conflict rates stay near zero for $K\le 3$ and increase with fault count, reaching 40.2\% surface MWPM and 49.0\% color BP+OSD-0 disagreement at $K=20$. FSS stays inside the low-conflict middle window, while high fixed noise allocates budget to $K\ge 14$. Second, FSS suppresses label conflicts below fixed noise across both codes. On the $d=5$ surface code ($p=0.001$), FSS ($\bar K=8.36$) yields 7.51\% MWPM disagreement, 3.16\% BP+OSD-0 disagreement, and an ILP-certified strong-conflict rate of 0.99\%. These rates beat similar-mean $q=10p$ ($\bar K=8.50$: 8.61\% MWPM, 4.12\% BP+OSD-0) and stay far below $q=15p, 20p$ (up to 29.59\% MWPM and $\ge 1.94\%$ ILP strong conflict). On the $d=7$ color code ($p=0.001$), FSS holds BP+OSD-0 disagreement to 5.73\% and the heuristic strong-conflict rate to 0.27\%, both below $q=5p$. By contrast, collapse-inducing $q=10p$ jumps $>5.4\times$ (31.11\% BP+OSD-0, 1.49\% strong conflict), and $q=15p, 20p$ reach 4.03\% and 7.71\% strong conflict (up to $28.6\times$).

On the color code at $q=10p$, we discarded the 34.2\% of examples that disagreed with BP5+OSD-0. The audit in Figure~\ref{fig:bad-sample}(a) uses BP20, which accounts for the different flagging rates. The share with $K\le5$ changed from 0.58\% to 0.73\%, still far below the 29.1\% at $q=5p$. Over 4k updates on two paired seeds, the mean LER fell from 10.59\% (one seed at 12.42\%) to 4.94\%, a 53.4\% reduction. Learning thus improved while low-fault examples remained scarce. Filtering also changes the syndrome and label frequencies. Moreover, changing only the head activation to LeakyReLU restored discrimination in all three previously collapsed seeds at 10k updates at $q=10p$ (Appendix~B). Together these interventions implicate both the training distribution and the optimization dynamics.

A longer surface-code comparison asks whether elevated fixed noise plus post-hoc heuristic cleaning can replace FSS (Figure~\ref{fig:bad-sample}(c)). Dropping or flipping the 19.2\%--30.1\% MWPM disagreements on surface-code $q=15p, 20p$ accelerates early 10k convergence. By 50k updates, however, all four cleaned models plateau near the MWPM reference level ($1.225\text{--}1.285\times 10^{-4}$ vs.\ MWPM at $1.273\times 10^{-4}$). This is 54\% worse than uncleaned $q=15p$ Raw ($0.796\times 10^{-4}$) and far behind 50k FSS ($0.781\times 10^{-4}$). For a deterministic reference decoder, discarding every disagreement leaves only labels consistent with its decisions. Flipping every disagreement imposes those decisions on the full stream. Both procedures remove examples that could teach the network to correct the reference decoder.

Cross-distance fault-count analysis on the $d=7$ surface code shows a related shift in fault counts at larger volume (Appendix~C, Figure~\ref{fig:d7-scaling}). Fixed noise rates $q=0.008$ and $q=0.010$ showed no collapse at $d=5$ ($\bar K=8.5$ at $q=0.010$), but push $d=7$ into a regime with more high-count examples ($\bar K=19.3$ and $24.0$) with 1/4 all-zero collapse, whereas $d=7$ FSS stays bounded ($\bar K=16.74, K\le 25$) with zero collapse.

\paragraph{Offline audit and online selection solver configurations.}
For $d=5$ surface-code offline audits, serial min-sum BP20+OSD-0 (where BP$N$ denotes a maximum of $N$ belief-propagation iterations) screens opposite-class candidates with $c_p(e')<c_p(e)$. HiGHS~1.11.0 (1.0~s limit per shot) then solves global and opposite-class minimum-cost ILPs to certify exact two-class strong conflict ($\Delta c>\ln 10$). Full $d=5$ audit rates are 7.51\% MWPM, 3.16\% BP20, and 0.99\% ILP for FSS ($\bar K=8.38$ sample mean), and 8.61\% MWPM and 4.12\% BP for $q=10p$ ($\bar K=8.50$). Higher fixed noise reaches 19.00\% MWPM, 11.21\% BP, and $\ge 1.66\%$ ILP at $q=15p$, and 29.59\% MWPM, 20.47\% BP, and $\ge 1.94\%$ ILP at $q=20p$. For the $d=7$ color code, serial BP5/BP20+OSD-0 searches opposite-class candidates, while the same-class upper bound takes the minimum of $c_p(e)$ and serial BP20+OSD-0 on the parity-augmented matrix $[H;L]$ (enforcing $Le'=y$).

In 20M-scale $d=5$ online FSS streams, parallel BP50+OSD-0 nominates an opposite-class candidate $e'$. Only when $c_p(e)-c_p(e')>\ln 10 + \varepsilon_{\mathrm{tol}}$ does HiGHS (0.25~s limit) compute a certified same-class lower bound $b(s,y)$ and flag a strong conflict under
\begin{equation}
   \Delta c \equiv b(s,y)-c_p(e') > \ln 10 + \varepsilon_{\mathrm{tol}},
   \quad \varepsilon_{\mathrm{tol}}=10^{-8}\max\bigl(1,|b(s,y)|,|c_p(e')|\bigr).
   \label{eq:online-gate}
\end{equation}
This pipeline flags 71,779 of 20.48M shots (0.35\%): per 256k block, it triggers $\sim 1.9\%$ (4,946) BP candidates and $\sim 0.33\%$ (854) ILP certifications, costing $\sim 441$~s on 16 CPU cores. Per-$K$ flagged rates are 0\%, 0.005\%, 0.036\%, and 0.086\% for $K=2,3,4,5$, and 0.34\%--0.47\% for $K\ge 8$. On 100k $d=7$ color-code online streams, parallel min-sum BP20+OSD-0 screening is verified by parallel product-sum BP50+OSD-0, flagging 30,419 shots (0.0303\%, 8.95~h extra CPU time). Switching to unconstrained serial two-class BP5/BP20 raises detection $19\times$ to 0.570\% at $\Delta c>0$ (0.457\% at $\Delta c>\ln 10$). Per-$K$ rates stay $\approx 0\%$ for $K\le 3$, 0.02\% at $K=4$, and 0.07\% at $K=5$, whereas $K\ge 10$ reaches 5.37\% (7.06\% of training shots).

\paragraph{Single-seed late-stage (90k--100k) paired ablations.}
Both late-stage ablations fork from archived 90k checkpoints and optimizer states over 10 identical fresh blocks (2.56M shots), where the unedited baseline reproduces archived 100k predictions bit-for-bit. On $d=5, p=0.005$ ($q=2p=0.010$, native cost $c_{0.005}$), we combine serial BP10+OSD-0 screening, same-class $[H;L]$ BP20+OSD-0 verification, and relaxed $\Delta c>0$ HiGHS ILP certification. This yields 99,151 two-class BP candidates (3.87\%) and 12,213 ILP-certified conflicts (0.48\%; 0.08\% at $\Delta c>\ln 10$), so ILP rejects 87.7\% of BP candidates. On 4M locked test shots at 100k updates (baseline 0.9402\%), relaxed ILP flipping gives 0.9413\% ($+0.12\%$; $+0.16\%$ on all 20M shots, $z_{\mathrm{M}}=-1.83$), MWPM-matched replacement adds $+0.23\%$, and zero-weight filtering adds $+0.34\%$. Unbiased $(K,y)$ replacement shots worsen LER by $+0.64\%$ ($z_{\mathrm{M}}=-3.20$), and uncertified two-class BP flipping degrades it to 0.9681\% ($+2.96\%$, $z_{\mathrm{M}}=-10.06$). On the $d=7$ color code ($p=0.001$, averaged over 94k--100k checkpoints on 20M test shots), high-margin ($\Delta c>\ln 10$) serial BP flipping ($-0.32\%$) and zero-weight filtering ($-0.15\%$) yield only marginal shifts, whereas zero-margin ($\Delta c>0$) flipping ($+0.46\%$) and both replacement variants ($+0.35\%, +0.49\%$) slightly trail the unweighted baseline.

\clearpage
\section{Posterior-preserving syndrome stratification: exact dynamic-programming sampler, controlled verification, and four-seed records}

This appendix provides the exact two-step dynamic-programming (DP) sampling algorithm and exactness proof for Main Text Section~2.3, together with the exact $d=3$ stress tests, independent $d=5$ density sweep, and full four-seed paired benchmark records supporting Main Text Sections~3.1--3.3.

\paragraph{Exact two-step dynamic-programming sampler and proof.}
The example in Main Text Figure~3 illustrates the two recursions below. Consider a detector mask $A$ of size $n=|A|$ whose incident mechanism sets $G_i = \{j : H_{ij}=1\}$ are pairwise disjoint ($G_i \cap G_{i'} = \emptyset$ for $i\neq i'$). Number the selected mask detectors locally as $1,\dots,n$ and write $a_i = \bigoplus_{j\in G_i} e_j$ for the syndrome bit of row $i$. Because the groups $G_i$ are disjoint and DEM fault mechanisms are independent Bernoulli variables with trigger probabilities $r_j = r_j(p)$, the bits $a_1,\dots,a_n$ are mutually independent. Evaluating $\mathbb{E}_p[(-1)^{a_i}] = \prod_{j\in G_i}(1-2r_j)$ yields the exact activation probabilities
\begin{equation}
   a_i = \bigoplus_{j\in G_i} e_j,
   \qquad
   u_i = P_p(a_i = 1) = \frac{1 - \prod_{j\in G_i}(1-2r_j)}{2},
   \qquad
   T = \sum_{i=1}^{n} a_i.
   \label{eq:app-dp-u}
\end{equation}

\emph{Step 1 (Sample active mask detectors).} Let $F(i,k)$ denote the target probability of obtaining exactly $k$ activations among mask rows $i,\dots,n$. Row $i$ either stays inactive (leaving $k$ activations for rows $i+1,\dots,n$) or activates (leaving $k-1$), yielding the backward recursion
\begin{equation}
   F(i,k) = (1-u_i)F(i+1,k) + u_i F(i+1,k-1),
   \label{eq:app-dp-f}
\end{equation}
with boundary conditions $F(n+1,0)=1$ and $F(i,k)=0$ for impossible $(i,k)$. Starting from $k=t$ and scanning $i=1,\dots,n$ in order, we draw $a_i\in\{0,1\}$ with conditional probability
\begin{equation}
   \Pr(a_i=1 \mid k\text{ activations remaining}) = \frac{u_i F(i+1,k-1)}{F(i,k)},
   \label{eq:app-dp-fa}
\end{equation}
and update $k \leftarrow k - a_i$.

\emph{Step 2 (Sample faults within each detector group).} Given $a_i$, index the mechanisms in $G_i$ locally as $1,\dots,h$ and let $B(j,b)$ be the probability that faults $j,\dots,h$ have parity $b\in\{0,1\}$. A fault at index $j$ flips the required remaining parity, giving
\begin{equation}
   B(j,b) = (1-r_j)B(j+1,b) + r_j B(j+1,b\oplus 1),
   \label{eq:app-dp-b}
\end{equation}
with $B(h+1,0)=1$ and $B(h+1,1)=0$. Starting from $b=a_i$ and scanning $j=1,\dots,h$, we draw each mechanism via
\begin{equation}
   \Pr(e_j=1 \mid \text{remaining parity } b) = \frac{r_j B(j+1,b\oplus 1)}{B(j,b)},
   \label{eq:app-dp-be}
\end{equation}
and update $b \leftarrow b \oplus e_j$. Groups with $a_i=0$ must still be sampled by Eq.~\eqref{eq:app-dp-be} so that even-parity cancelling fault combinations retain their exact probability mass.

\emph{Step 3 (Free mechanisms and exactness).} Every mechanism outside $\bigcup_{i\in A} G_i$ is drawn independently at its natural probability $r_j$, and $(s,y)=(He,Le)$ is computed from the complete history $e$. Along any feasible activation pattern $a=(a_1,\dots,a_n)$ with $\sum_i a_i = t$, multiplying the probabilities of the realized bits from Eq.~\eqref{eq:app-dp-fa} (using the complementary probability for each zero) over $i=1,\dots,n$ telescopes all intermediate $F$ factors and leaves $P_p(a)/F(1,t) = P_p(a\mid T=t)$. Likewise, multiplying the probabilities of the realized bits from Eq.~\eqref{eq:app-dp-be} within each group telescopes all intermediate $B$ factors, and independence across groups and free mechanisms yields $P_p(e\mid a)$. Consequently, for every history $e$ with $T(He)=t$, the sampling probability is exact:
\begin{equation}
   Q_t(e) = P_p(a\mid T=t)\,P_p(e\mid a) = \frac{P_p(a)}{P_p(T=t)}\,\frac{P_p(e)}{P_p(a)} = P_p(e\mid T=t).
   \label{eq:app-dp-exact}
\end{equation}
Precomputing $F$ and $B$ requires $O(n t_{\max} + m)$ memory and time per mask, and each exact draw takes $O(n+m)$ operations prior to syndrome reconstruction.

\paragraph{Computing the full fault-count law for a matched control.}
For a given mask, let $U$ contain the mechanisms outside all selected groups. For any group $J$, define $D_J(z)=\prod_{j\in J}(1-r_j+r_jz)$, with $D_\emptyset=1$. The even and odd parts $D_J^\pm(z)=[D_J(z)\pm D_J(-z)]/2$ separate the two possible detector readings. The joint probability generating function of the fault count and the masked detector count is
\[
 \Phi_A(z,u)=D_U(z)\prod_{i\in A}\left[D_{G_i}^+(z)+uD_{G_i}^-(z)\right].
\]
Each fault contributes one power of $z$. Each group with odd parity contributes one power of $u$, irrespective of how many faults fired in it. The product follows from the disjointness and independence used in the sampler. In particular, $\Phi_A(z,1)=D_{\{1,\ldots,m\}}(z)$ and $\Phi_A(1,u)$ generates the physical mask probabilities $\rho_{A,t}$.

For mask probabilities $\lambda_A$ and count probabilities $v_{A,t}$ including the natural fraction, the full set of matching weights is
\[
 w_k^{\rm match}=\sum_A\lambda_A\sum_{t:\rho_{A,t}>0}
   v_{A,t}\frac{[z^ku^t]\Phi_A(z,u)}{\rho_{A,t}},\qquad 0\le k\le m .
\]
Here brackets extract coefficients. The ratio is $P_p(K=k\mid T_A=t)$, so the weights sum to one. Setting $v_{A,t}=\rho_{A,t}$ recovers the physical count law for every mask mixture. The control draws from $P_p(e\mid K=k)$ with these weights, including the tail beyond the optimized FSS cutoff. This coefficient calculation is one way to verify a proposed match. Its cost is separate from the per-draw cost of the two sampling recursions.

\paragraph{Exact \texorpdfstring{$d=3$}{d=3} stress test and finite-training mask controls.}
In a two-round $d=3$ rotated surface-code memory at $p=0.001$ (16 detectors, 107 unsplit DEM mechanisms), propagating exact $(s,y)$ probabilities over all $2^{16}$ syndromes directly verifies the posterior-shift mechanism (Main Text, Eq.~(5)). Using mask $A=\{0,3,4,11,12,15\}$ with $95\%$ forced $T=2$ and $5\%$ natural shots induces $w_1=0.00525$ and $w_2=0.88932$, so the matched-$K$ control increases the relative weight of $K=2$ over $K=1$ by $(w_2/\pi_2)/(w_1/\pi_1)\approx 2{,}968$. On the syndrome where only detector~2 fires (one $K=1$ history with $y=0$; 16 $K=2$ histories with $56.58\%$ mass on $y=1$), the conditional flip probability stays exact at $0.00336$ under PSS (target MAP LER $0.04582\%$) but flips to $0.53445$ under the matched-$K$ control (raising the target LER of the matched-$K$ decision rule to $1.625\%$; under a milder tilt $g(s)\propto 10^{T(s)}$, matched-$K$ incurs only $0.189\%$ relative excess LER).

\emph{Independent check of the population calculation.} The accompanying script \texttt{verify\_distance3.py} tracks the joint mass of $(K,s,y)$ after each mechanism. Start with unit mass at $(0,0,0)$. For mechanism $j$, retain a fraction $1-r_j$ at each state and send the remaining fraction $r_j$ to $(K+1,s\oplus H_{\cdot j},y\oplus L_j)$. Summing the final array at each masked count checks the coefficients of $\Phi_A$. For the two training laws, multiply the array by $v_T/\rho_T$ or $w_K^{\rm match}/\pi_K$, respectively, before summing over $K$. Both MAP rules are scored against the original array. This calculation uses floating-point arithmetic and no sampling. The independent check with Stim~1.15.0 and NumPy~2.4.6 agrees with the displayed posterior probabilities and MAP risks to their reported precision. It does not retrain the networks.

A companion finite-training control on the same $d=3$ circuit (32 paired seeds of a two-hidden-layer 64-unit MLP, 800 batches of 128) tests mask coverage and cross-mask shuffling. Using four masks covering only 13 of 16 detectors leaves the detector-5-only syndrome (target flip probability $0.9972$) under-represented (28 occurrences per run vs.\ 485 under six full-coverage masks), with all 32 models predicting $y=0$ under partial coverage versus $y=1$ under full coverage. Holding the six full-coverage masks fixed, shuffling shots across masks within each stage cuts mean target LER from $0.2904\%$ to $0.0959\%$ (matched-$K$ control: $0.0933\%$). Accordingly, all main PSS runs partition every detector across masks and shuffle across masks within every training block.

\paragraph{Independent \texorpdfstring{$d=5$}{d=5} density sweep.}
To compare sampling rules at identical fault-count distributions across densities, an independent 3D-CNN implementation (670,593 parameters, four paired seeds, 100k updates, 20M shared natural test shots) swept mean training fault count $\bar{K}\in\{2.72, 4, 6, 8.36, 10\}$ on the $d=5, p=0.001$ rotated surface code using ten masks of 12 detectors, $\epsilon=0.20$, and a matched-$K$ control copying PSS's exact induced fault-count distribution (including $K>13$). Table~\ref{tab:pss-density-sweep} and Main Text Figure~4 summarize the 100k LER, target negative log-likelihood (NLL), tail mass $P_{\mathrm{train}}(K>13)$, and exact probability-weighted error contribution across all 1,405,326 double-fault ($K=2$) pairs. Whereas the unoptimized matched-$K$ control degrades steeply once $\bar{K}\ge 8.36$ (LER rising to $9.966\times 10^{-5}$, NLL peaking at $6.931\times 10^{-4}$, and $K=2$ error contribution climbing to $0.2942\times 10^{-5}$), PSS remains nearly flat in LER ($7.049\text{--}7.319\times 10^{-5}$ across $\bar{K}=6\text{--}10$) and lower in target NLL ($2.418\text{--}2.740\times 10^{-4}$, up to $2.8\times$ lower than matched-$K$).

\begin{table}[!htbp]
\centering
\caption{Independent $d=5$ rotated surface-code ($p=0.001$) density sweep at 100k updates (four paired seeds, 20M shared test shots, ten masks of 12 detectors, $\epsilon=0.20$). The matched-$K$ control copies PSS's exact unoptimized bimodal fault-count marginal at each $\bar{K}$ (where $\bar{K}=8.36$ matches only the mean fault count of FSS (RegMix), not its smooth $K$ profile). Double-fault ($K=2$) error contributions are exact probability-weighted averages over all 1,405,326 fault pairs.}
\label{tab:pss-density-sweep}
\scriptsize
\setlength{\tabcolsep}{3.8pt}
\begin{tabular}{@{}lccccccc@{}}
\toprule
$\bar{K}$ & $T$ range & $P_{\mathrm{train}}(K>13)$ & \multicolumn{2}{c}{100k LER ($\times 10^{-5}$)} & \multicolumn{2}{c}{100k NLL ($\times 10^{-4}$)} & $K=2$ err.\ ($\times 10^{-5}$) \\
\cmidrule(lr){4-5}\cmidrule(lr){6-7}
 & & (\%) & PSS & Matched-$K$ & PSS & Matched-$K$ & PSS / Matched-$K$ \\
\midrule
2.72 & 1--4   & 0        & 8.000 & 8.075 & 2.728 & 2.974 & 0.0241 / 0.0531 \\
4    & 2--6   & 0.000009 & 7.385 & 7.336 & 2.491 & 3.139 & 0.0137 / 0.0645 \\
6    & 5--9   & 0.0031   & 7.068 & 7.315 & 2.418 & 4.621 & 0.0094 / 0.0833 \\
8.36 & 8--12  & 0.916    & 7.049 & 8.316 & 2.492 & 6.931 & 0.0233 / 0.2908 \\
10   & 10--12 & 8.750    & 7.319 & 9.966 & 2.740 & 4.717 & 0.0380 / 0.2942 \\
\bottomrule
\end{tabular}
\end{table}

\begin{figure}[!h]
\centering
\includegraphics[width=0.98\linewidth]{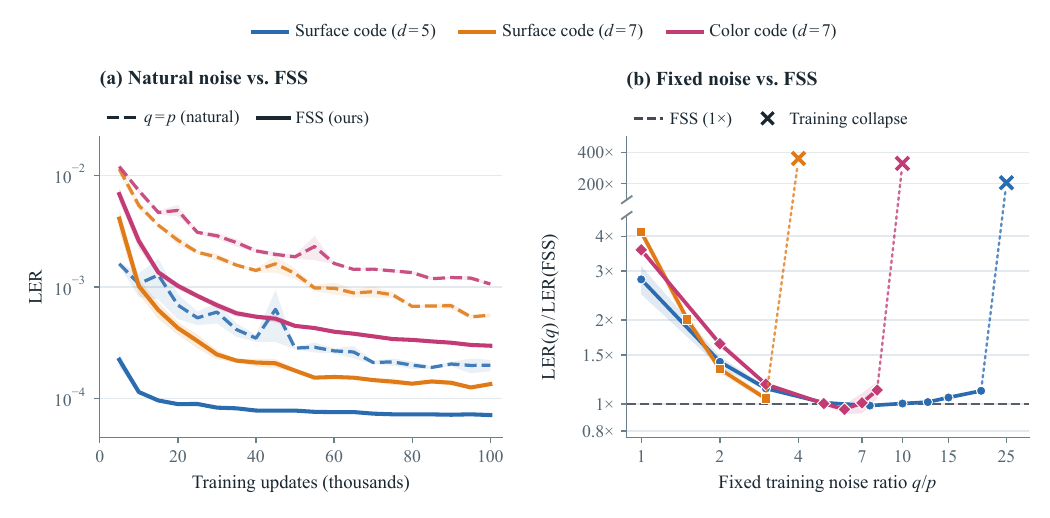}
\caption{(Color online) Core 100k-update comparison across distances, noise rates, and code families (four-seed means, $\pm 1$ SEM shading, 20M-shot 100k endpoints). Color encodes the benchmark (blue: surface code $d=5, p=0.001$; orange: surface code $d=7, p=0.002$; magenta: color code $d=7, p=0.001$). (a) Log-scale learning curves comparing natural training ($q=p$, dashed) and FSS (ours, solid). (b) Fixed-budget 100k LER ratio $\mathrm{LER}(q)/\mathrm{LER}(\mathrm{FSS})$ versus $q/p$ (log--log axes; markers indicate evaluated fixed-$q$ points). The broken-axis upper strip shows collapsed four-seed mean ratios ($\times$ markers) at training-collapse onset ($4p$: $349\times$; $10p$: $313\times$; $25p$: $204\times$).}
\label{fig:fixed-sweep}
\end{figure}

\paragraph{Four-seed paired benchmark records and natural-reserve (\texorpdfstring{$\epsilon$}{eps}) ablation.}
Table~\ref{tab:pss-4seed-records} reports the exact per-seed 100k outcomes for our primary PSS evaluation ($\epsilon=0.05$) paired against the archived FSS (RegMix) seeds on identical 20M-shot locked test sets, and Main Text Figure~5 shows the learning curves. Figure~\ref{fig:fixed-sweep} compares FSS with the fixed-rate baselines. Greedy descending-degree coloring produces 9 masks of sizes 13--14 on $d=5$ surface (forced $T\in\{6\text{--}10\}$, $\bar{K}=8.36$), 11 masks of sizes 30--31 on $d=7$ surface ($T\in\{11\text{--}15\}$, $\bar{K}=16.74$), and 15 masks of sizes 8--9 on $d=7$ color ($T\in\{4\text{--}8\}$, $\bar{K}=6.63$).

We also compared $\epsilon=0.05$ against $\epsilon=0.20$ on paired seed~0 across all three benchmarks (matching the same target $\bar{K}$). Lowering $\epsilon$ from $0.20$ to $0.05$ cuts upper-tail probabilities ($P_{\mathrm{train}}(K\ge 11)$ from $34.6\%$ to $11.0\%$ on $d=5$ surface; $P_{\mathrm{train}}(K\ge 22)$ from $17.1\%$ to $3.9\%$ on $d=7$ surface), accelerating early convergence by $\sim 2\times$ while leaving 100k surface-code accuracy nearly unchanged ($d=5$: $0.00661\%$ vs.\ $0.00659\%$, NLL $2.292$ vs.\ $2.330\times 10^{-4}$, McNemar $z_{\mathrm{M}}=-0.14$; $d=7$: $0.01288\%$ vs.\ $0.01265\%$, NLL $4.220$ vs.\ $4.251\times 10^{-4}$). On the $d=7$ color code, however, retaining $\epsilon=0.20$ improves seed-0 100k LER from $0.03517\%$ (NLL $10.740\times 10^{-4}$) to $0.03114\%$ (NLL $9.530\times 10^{-4}$), within $2.5\%$ of FSS seed~0 ($0.03039\%$), consistent with greater exposure to low-weight syndromes. At fixed mean count, varying the natural fraction also changes the forced component, so this comparison does not isolate coverage.

\clearpage
\begin{table}[!h]
\centering
\caption{Per-seed 100k-update PSS ($\epsilon=0.05$) records paired against archived FSS (RegMix) on identical 20M-shot locked test sets. All 12 PSS runs reuse the FSS mean densities without a separate search and suffer zero training collapse. PSS NLL is in units of $10^{-4}$ per shot, and $K=2$ reports PSS double-fault error counts on 20M shots.}
\label{tab:pss-4seed-records}
\scriptsize
\setlength{\tabcolsep}{3.0pt}
\begin{tabular}{@{}lcccccc@{}}
\toprule
Benchmark (masks, $\bar{K}$) & Seed & FSS 100k (\%) & PSS 100k (\%) & NLL & $K=2$ & vs.\ FSS \\
\midrule
\multirow{5}{*}{\shortstack[l]{Surface $d=5,\,p=0.001$\\(9 masks, 13--14, $\bar{K}=8.36$)}}
  & 0 & 0.00698 & 0.00661 & 2.292 & 1 & $-5.3\%$ \\
  & 1 & 0.00709 & 0.00654 & 2.343 & 2 & $-7.7\%$ \\
  & 2 & 0.00720 & 0.00642 & 2.227 & 1 & $-10.8\%$ \\
  & 3 & 0.00720 & 0.00650 & 2.327 & 2 & $-9.8\%$ \\
  & Mean $\pm$ SEM & $0.00712\pm 0.00005$ & $\mathbf{0.00652\pm 0.00004}$ & $2.297\pm 0.026$ & 1.5 & $\mathbf{-8.43\%}$ \\
\midrule
\multirow{5}{*}{\shortstack[l]{Surface $d=7,\,p=0.002$\\(11 masks, 30--31, $\bar{K}=16.74$)}}
  & 0 & 0.01367 & 0.01288 & 4.220 & 0 & $-5.8\%$ \\
  & 1 & 0.01351 & 0.01396 & 4.688 & 4 & $+3.3\%$ \\
  & 2 & 0.01333 & 0.01207 & 3.950 & 0 & $-9.5\%$ \\
  & 3 & 0.01342 & 0.01267 & 4.118 & 0 & $-5.6\%$ \\
  & Mean $\pm$ SEM & $0.01349\pm 0.00007$ & $\mathbf{0.01290\pm 0.00039}$ & $4.244\pm 0.158$ & 1.0 & $\mathbf{-4.37\%}$ \\
\midrule
\multirow{5}{*}{\shortstack[l]{Color $d=7,\,p=0.001$\\(15 masks, 8--9, $\bar{K}=6.63$)}}
  & 0 & 0.03039 & 0.03517 & 10.740 & 198 & $+15.7\%$ \\
  & 1 & 0.02810 & 0.02947 & 9.209  & 121 & $+4.9\%$ \\
  & 2 & 0.03036 & 0.03240 & 10.026 & 149 & $+6.7\%$ \\
  & 3 & 0.03016 & 0.03333 & 10.601 & 186 & $+10.5\%$ \\
  & Mean $\pm$ SEM & $\mathbf{0.02976\pm 0.00055}$ & $0.03259\pm 0.00119$ & $10.144\pm 0.348$ & 163.5 & $+9.54\%$ \\
\bottomrule
\end{tabular}
\end{table}

For the 100k PSS and FSS comparisons in Section~3.3 of the main text, the four paired seeds measure training variability on the same test set. We report nominal paired $p$-values alongside the signs of the differences. Even four concordant pairs give a two-sided exact sign-test probability of $2/2^4=0.125$ under independent fair signs. At a Bonferroni threshold of $0.05/3$ across the three circuits, only the distance-five comparison passes.

\clearpage
\section{Training distributions and additional selection controls}

\begin{figure}[!htbp]
\centering
\includegraphics[width=0.96\linewidth]{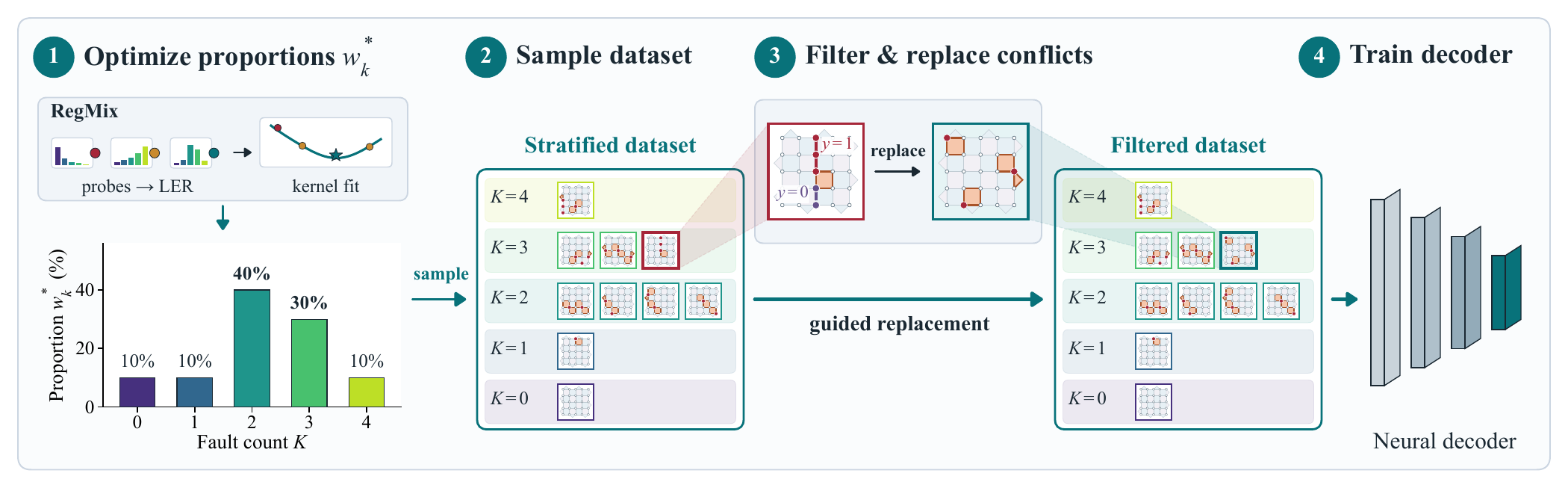}
\caption{(Color online) FSS benchmark path ($1\to2\to4$) and the separate guided-replacement control (step~3). The core benchmarks pass every stratified example to the decoder with its physical label. The proportions are illustrative.}
\label{fig:extended}
\end{figure}

The guided replacement control inserts step~3 in Figure~\ref{fig:extended}. The core FSS benchmarks omit this step.

Treating each stratum $K$ as a data domain, we compare four proportion-selection rules on the distance-five surface code ($p=0.001$):
\begin{itemize}
\item[(1)] \textbf{Direct sweep:} We construct 28 baseline-agnostic proportion proposals combining one uniform distribution, single-stratum spikes, contiguous windows, and space-filling Dirichlet samples. We train each for 10k updates across two paired search seeds and select the candidate with lowest mean LER on a 2M-shot target development set.
\item[(2)] \textbf{FSS (RegMix):} Reusing the same 28 short-run observations, we fit a regularized Gaussian-kernel regression model to smoothed log-LER $\ln(\LER + 0.5/N_{\mathrm{dev}})$ ($N_{\mathrm{dev}}=2\times 10^6$). We score candidates within a total-variation neighborhood of the observed support and average the 50 proportion vectors with the lowest predicted errors. Because this kernel-regression rule achieves the lowest development LER among all four rules, we adopt it as our default FSS method throughout the paper.
\item[(3)] \textbf{DoReMi:} Following group distributionally robust optimization, we train two 10k-update reference models on the uniform-$K$ distribution. We then train two 10k-update proxy models that dynamically increase the proportion of strata with high excess loss over the reference, and adopt their time-averaged proportions as the final distribution.
\item[(4)] \textbf{DeMix:} Starting from two paired 2k-update uniform-$K$ warmup checkpoints, we fine-tune separate stratum branches for $K=0,\dots,13$ to 10k updates. We linearly merge branch parameter deltas under each of the 28 candidate proportion vectors and pick the merged model minimizing development LER.
\end{itemize}
After selection, each training distribution is fixed and evaluated with fresh seeds. We apply the same 28-proposal $\times$ two 10k-seed FSS search (560k updates, 2M development set) to the $d=7$ surface code ($p=0.002$) and the $d=7$ color code ($p=0.001$); Appendix~C details the higher-noise $p=0.005$ search configuration.

\begin{figure}[!t]
\centering
\includegraphics[width=1.0\linewidth]{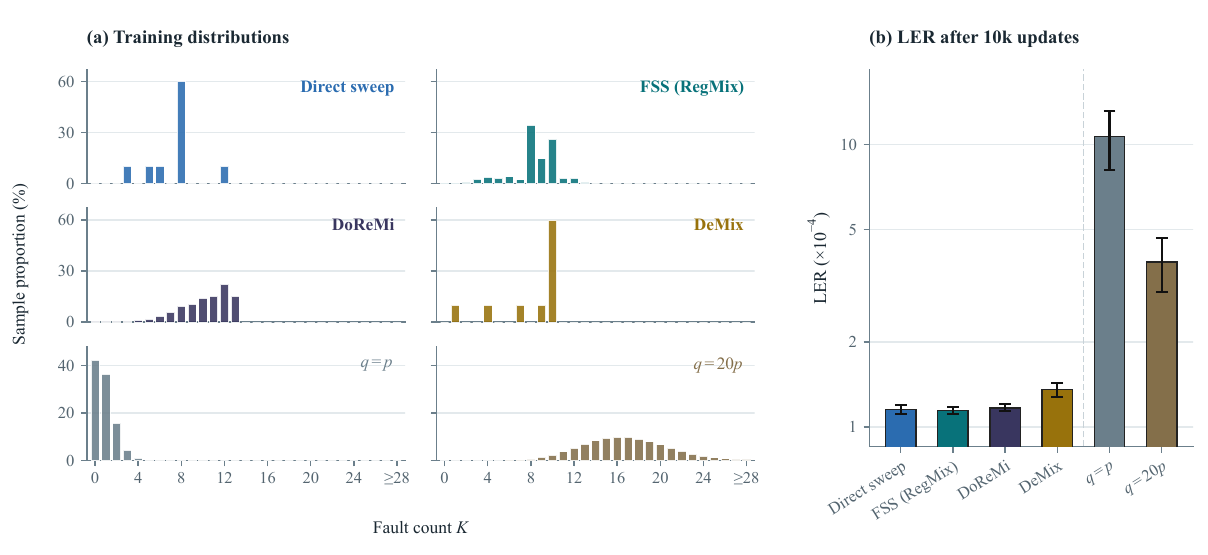}
\caption{(Color online) Proportion-selection comparison and 10k-update results on the distance-five surface code ($p=0.001$). (a) Learned sample proportions from the four selection rules (direct sweep, FSS (RegMix), DoReMi, DeMix) alongside the expected fault-count marginals of two fixed-noise extremes ($q=p$ and $q=20p$). (b) Target LER at 10k updates on 20 million test shots on a continuous log vertical axis; bars show four-seed means and error bars show one standard error.}
\label{fig:surface-quota}
\end{figure}

\begin{figure}[!htbp]
\centering
\includegraphics[width=0.96\linewidth]{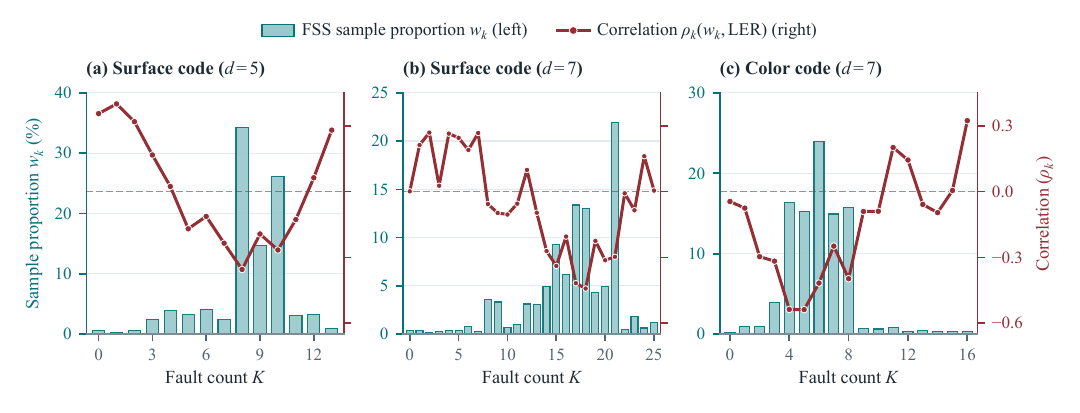}
\caption{(Color online) Fault counts selected by FSS. Bars give the selected proportions (left axis) and the curve gives the Spearman correlation between each count's proportion and 10k development error over 28 proposed mixtures (right axis). (a) Surface code, $d=5$, $p=0.001$. (b) Surface code, $d=7$, $p=0.002$. (c) Color code, $d=7$, $p=0.001$ (sparse tail above $K=16$ omitted).}
\label{fig:regmix-mech}
\end{figure}

We examine why we select the RegMix kernel-regression rule for FSS over alternative selection rules (Figure~\ref{fig:surface-quota}). We also show how the optimized FSS sample proportions align with per-stratum rank correlations (Figure~\ref{fig:regmix-mech}) and 100k per-$K$ error decompositions (Appendix~A, Figure~\ref{fig:per-k-errors}).

Figure~\ref{fig:surface-quota}(a) compares the four learned distributions on the $d=5$ surface code ($p=0.001$) against expected marginals at $q=p$ and $q=20p$. Natural noise concentrates at $K\le 2$ and $q=20p$ creates more mass at high $K$, while the four selection rules produce distinct proportion profiles within $K=0,\dots,13$. At 10k updates (Figure~\ref{fig:surface-quota}(b)), FSS (RegMix, 0.01145\%), direct sweep (0.01153\%), and DoReMi (0.01168\%) agree within one standard error. All three beat $q=p$ (0.10679\%), $q=20p$ (0.03839\%), best fixed noise $q=10p$ (0.01279\%), and the DeMix-selected distribution (0.01357\%, evaluated with four fresh seeds trained on candidate~11). The shapes suggest one possible explanation. Unlike nearly disjoint text domains, QEC strata share syndromes $s$ with opposite labels, creating nonlinear cross-stratum posterior coupling that may be difficult to capture by linearly merging DeMix parameter updates. Meanwhile, DoReMi increases the proportion of strata with high excess loss; because high-$K$ strata carry strong irreducible label noise, its proportions drift onto $K=12,13$. FSS directly regresses target development LER and averages low-error neighbors into a smooth distribution, balancing coverage, posterior shift, and tail truncation (Appendix~A, Figures~\ref{fig:sweep} and~\ref{fig:short-long} report all 28 candidate evaluations and 10k--50k rank tracking).

Which fault counts tend to receive more weight in successful proposals? For each $k$, we compute the Spearman correlation $\rho_k$ between $w_k$ and the 10k development LER across the 28 proposals. Ranking limits the influence of unusually large errors in collapsed runs. Negative correlations identify strata that receive more weight in proposals with lower error (Figure~\ref{fig:regmix-mech}).

On the distance-five surface code, correlations are positive at $K=0$--3 and $12,13$ and negative at $K=5$--11, reaching $\rho_8=-0.36$. FSS concentrates on $K=8$--10. On the distance-seven surface code, correlations are positive at $K=1$--7 and most $K\ge22$. The negative region spans $K=14$--21 ($\rho_{18}=-0.44$) and receives 78.1\% of the selected mass ($\bar K=16.74$, $K\le25$). The local dip at $K=9$ in the smaller circuit and the peak at $K=21$ in the larger one reflect the discrete support of the leading proposals. On the color code, 86.2\% of the mass falls at $K=4$--8, with a peak at $K=6$ and the lowest correlation at $K=5$ ($\rho_5=-0.54$). Correlations are positive at $K=11,12$ and $K\ge15$.

Leave-two-out pairwise ranking accuracies are 77.2\%, 74.6\%, and 69.6\% for the distance-five surface, distance-seven surface, and 25-stratum color-code searches, respectively. The correlations describe the same proposals used to fit RegMix. Increasing one share necessarily displaces others, so these profiles cannot isolate the effect of adding examples at a single count.

The 100k per-$K$ error decomposition (Appendix~A, Figure~\ref{fig:per-k-errors}) is consistent with this U-shaped trade-off. On the $d=5$ surface code, natural training incurs 2.4--3.4$\times$ more errors than FSS across the core $K=3\text{--}5$ strata. Conversely, MWPM and ILP make zero errors on the sampled $K=2$ stratum, whereas raising fixed noise from $q=5p$ to $20p$ monotonically increases neural $K=2$ errors $4.3\times$ (from 10.0 to 43.2) and degrades $K=3$ accuracy. This pattern is compatible with cross-stratum posterior shift, although errors of a trained network alone cannot establish a shift, while FSS achieves the lowest neural error on $K=4$. On the $d=7$ color code, both FSS and $q=5p$ cut $K=3\text{--}6$ errors by 68\%--75\% versus $q=p$ and beat BP+OSD-0 in every stratum, with FSS edging out $q=5p$ on $K=2,3,4$.

The FSS search favors intermediate fault counts above the strata responsible for most test errors. On the distance-five surface code the selected mean is 8.36, while errors concentrate at $K=3$--5. On the color code the corresponding values are 6.63 and $K=2$--5. One possible explanation is that several spatially separated clusters provide useful local examples in a single convolutional pass. The larger distance-seven surface circuit has 336 detectors compared with 120 at distance five and admits a selected mean of 16.74. The color circuit has 126 detectors but a broader range of mechanism degrees. These comparisons motivate a role for local overlap, although detector count, connectivity, and noise vary together and the experiments do not directly measure gradient contributions from individual clusters.

\paragraph{Within-stratum interventions.}
On FSS stratified streams where conflicts are already rare, we test whether online within-stratum data selection provides further gains. Starting from a shared 2k-update unweighted BCE warmup, we evaluate guided replacement, which substitutes each flagged strong-conflict shot with an independent replacement shot matched on $(K, y)$ and reference-decoder correctness to preserve the $K$ proportions, label balance, and difficulty composition. Using the same FSS distribution, data stream, and 2k warmup on the $d=5$ surface code, we compare guided replacement against seven within-stratum controls grouped into three families. First, mixing controls compare guided mixing (splitting BCE loss equally between each flagged shot and its matched replacement shot) against random mixing at random positions matched on $(K,y)$ and MWPM correctness. Second, reweighting controls compare Important~$\times 2$ (doubling the loss on MWPM-incorrect shots that have a feasible BP+OSD-0 same-class chain) against matched random~$\times 2$ on random subsets of the same size within each stratum. Third, loss and gradient baselines include Focal Loss ($\gamma=2$) and two gradient-alignment methods using a 200k target reference set. Specifically, validation-gradient reweighting (Val.\ gradient) reweights shots within each $K$ by output-layer gradient alignment, while Output LESS selects high-alignment candidates per $K$ from warmup output-layer Adam directions.

Since FSS already keeps strong conflicts below 1\%, we next test how much additional gain within-stratum data selection provides. Appendix~D, Figure~\ref{fig:sample-treatment} summarizes the 50k paired comparison across all nine treatments and the per-$K$ conflict-flagged rates across both codes.

The relevant baseline for deciding whether to add a selection step is FSS with unweighted BCE. At 50k updates on the distance-five surface code ($p=0.001$), guided replacement gives the lowest mean LER, $7.71\times10^{-5}$ versus $7.81\times10^{-5}$ for BCE. The estimated reduction is $0.95\times10^{-6}$ (95\% CI $[-1.49,3.39]\times10^{-6}$). At 100k updates the estimated reductions are $0.33\times10^{-6}$ on the same circuit and $-0.68\times10^{-6}$ on the distance-seven color code. Both intervals include zero.

The choice of comparator matters. At 50k updates, guided replacement outperforms validation-gradient reweighting and Output LESS by $13.58\times10^{-6}$ and $38.69\times10^{-6}$, respectively (Bonferroni 95\% CIs $[1.33,25.82]\times10^{-6}$ and $[16.50,60.88]\times10^{-6}$). All six comparisons with non-gradient treatments have intervals spanning zero, including the comparisons of guided and random mixing and of Important~$\times 2$ and matched random~$\times 2$ (Figure~\ref{fig:sample-treatment}(a)).

We combine per-$K$ conflict decompositions (Figure~\ref{fig:sample-treatment}(b)--(c)) with two paired 90k--100k ablations over 2.56M fresh shots (one seed each; Appendix~D gives full counts and timings). Together, they establish three operating boundaries for single-history selection in fresh-sample streams:
\begin{itemize}
\item[(1)] \textbf{Few remaining conflicts in core strata (Figure~\ref{fig:sample-treatment}(b)--(c)):} Online ILP certification flags only 0.35\% of 20.48M surface-code FSS shots (leaving 99.65\% unchanged) and stays $\le 0.09\%$ on core $K=2\text{--}5$ strata that produce 94.7\% of test errors. Even relaxing offline exact ILP to $\Delta c>0$ yields only 1.84\% overall and $\le 0.07\%$ on $K=2\text{--}5$. On the $d=7$ color code, online BP+OSD-0 screening flags 0.0303\%, and two-class BP+OSD-0 raises detection to 0.570\% ($\Delta c>0$). Yet $K=2\text{--}5$ (74.4\%--74.8\% of errors) still remain $\le 0.07\%$, with flagged shots clustered in the rarely failing $K\ge 10$ tail.
\item[(2)] \textbf{Sensitivity to single-history selection at higher noise ($d=5, p=0.005$ late-stage ablation):} Under native cost $c_{0.005}$ on $q=2p$, exact ILP rejects 87.7\% of two-class BP candidates (3.87\% $\to$ 0.48\% at $\Delta c>0$). All five interventions worsen 100k LER relative to unweighted BCE (0.9402\%): relaxed ILP interventions raise LER by $+0.12\%$ to $+0.34\%$, while uncertified two-class BP flipping degrades it by $+2.96\%$ ($z_{\mathrm{M}}=-10.06$; Appendix~D details every control). The intervention tests sensitivity to the selection rule. It does not measure the difference between single-history and logical MAP decisions.
\item[(3)] \textbf{Heuristic approximation error without ILP certification ($d=7$ color late-stage ablation):} Averaged over 94k--100k checkpoints, high-margin ($\Delta c>\ln 10$) BP+OSD-0 gives only marginal shifts ($-0.32\%$ to $-0.15\%$), whereas zero-margin ($\Delta c>0$) flipping and replacement slightly trail the baseline ($+0.35\%$ to $+0.49\%$) in this single-seed comparison.
\end{itemize}
\paragraph{Accounting for selection and training updates.}
At batch size 256, a 100k run uses 25.6 million examples. Selecting FSS proportions costs 560k updates per circuit (143.36 million examples), compared with about 80k updates for a four-point fixed-rate sweep. FSS fits a vector of 14, 26, or 25 proportions. PSS uses only its mean for the controlled comparison. On the distance-five surface code the two methods reach the natural endpoint in 10k and 5k subsequent updates, respectively. Counting the search from scratch gives 570k for FSS and 565k for PSS under this protocol. The search is paid once in a joint experiment. With the same proportions reused, FSS first meets or beats the cost of natural training at seven runs on each circuit.

A tuned fixed rate changes the comparison. As an accounting example, charge 80k updates once for the rate sweep and 560k once for selecting the mean used by PSS. Apply the checkpoint counts in Main Text Table~2 to $n$ subsequent runs at the same target accuracy. On the distance-five surface code the totals in thousands of updates are $80+10n$ for fixed $10p$ and $560+5n$ for PSS. They coincide at $n=96$. The distance-seven surface code has equal per-run costs (20k), and on the color code PSS takes 30k versus 25k for fixed $5p$. In these two cases reuse cannot recover the extra search cost at this endpoint. These calculations assume repeatable checkpoint crossings and exclude data generation and evaluation time. The endpoint is the natural 100k error, so the comparison says little about reaching a lower error that only one method attains.

\clearpage
\section{Coverage guarantees and mask design}
\label{app:coverage}

\paragraph{Proof of Theorem 1.}
Keep the finite incidence matrix, mechanism set, library and target set fixed as $p\to0$. For each history,
\[
 P_p(e)=p^{K(e)}\left(\prod_{j:e_j=1}c_j+O(p)\right).
\]
All leading coefficients are positive. Summing over a syndrome gives $P_p(s)=\Theta(p^{k_*(s)})$. For any attainable pair $b=(A,t)$ we have $K\ge t$ on $T_A=t$. Conversely, choose one mechanism in each of $t$ nonempty selected groups and set all other mechanisms to zero. Disjointness ensures exactly $t$ activations. For $t=0$ take the empty history. Consequently
\[
 \rho_b=\Theta(p^t),\qquad \mathbb E_p[K\mid T_A=t]=t+O(p).
\]
The second estimate follows because all histories with more than $t$ faults have total probability $O(p^{t+1})$ in the event.

Let $\mathcal F_i$ describe the observations and choices through draw $i$, and let $x_i$ be the next distribution on pairs given that past. For a fresh history $e$ with syndrome $s$, the conditional sampling law is
\[
 Q_{i+1}(e\mid\mathcal F_i)=P_p(e)\sum_{b\in\mathcal B}x_{i,b}\Lambda_b(s).
\]
Dividing by the corresponding syndrome probability cancels the sum. This is a statement about the new draw given the past. Conditioning on future choices could disclose information about the current draw.

For $D_s=k_*(s)-\gamma_s$, every conditional visit probability is at most $C_s p^{D_s}$ for sufficiently small $p$, uniformly in the past and in $x_i$. This follows by taking the largest of finitely many pair probabilities. For a target with $D_s=D$, a union bound over $N$ draws gives probability at most $NC_s p^D$ of ever visiting it. Thus success with probability $1-\delta$ requires $N\ge(1-\delta)/(C_s p^D)$. Conversely, use an independent mixture with fixed positive weights on every pair. A pair attaining $\gamma_s>0$, or the natural fraction when $\gamma_s=0$, gives probability at least $c p^{D}$ for every target, with one constant $c>0$ by finiteness. The probability of missing any target is at most $M\exp(-Ncp^D)$. This proves both bounds. Section~2.4 of the main text gives $\gamma_s=\alpha_s$ for the unrestricted library. Constants may deteriorate with circuit size. The theorem does not take a joint limit in distance and noise.

\paragraph{Evaluating the density program.}
For the polynomial $\Phi_A$ in Appendix~E, coefficient extraction gives the required column cost directly,
\[
 \mu_b=\epsilon\sum_j r_j+
 (1-\epsilon)\frac{[u^t]\left.\partial_z\Phi_A(z,u)\right|_{z=1}}
 {[u^t]\Phi_A(1,u)}.
\]
Thus one can form the program from the physical rates, masks, counts and target histories. If each witness list contains a minimum history then $\ell_s=\Theta(P_p(s))$. In this case the uniform positive mixture used above also certifies the optimal sample-size exponent through $\mathsf B$. A list containing only higher-count histories can lose powers of $p$. None of these computations requires a minimum history for validity at fixed noise.

The largest common certified visit probability has the dual form
\[
 \tau_*=\max_{x\in\Delta_{\mathcal B}}\min_{s\in\mathcal S}(\mathsf B x)_s
       =\min_{\pi\in\Delta_{\mathcal S}}\max_{b\in\mathcal B}
         \sum_{s\in\mathcal S}\pi_s \mathsf B_{sb}.
\]
Indeed, maximizing a free scalar subject to $(\mathsf B x)_s$ exceeding or equaling it gives nonnegative dual weights $\pi_s$ summing to one. The multiplier of the normalization of $x$ bounds each weighted column sum from above. Feasibility and boundedness give equality by linear programming duality. If a candidate column has weighted sum at most $\tau_*$ under an optimal $\pi$, adding that column leaves $\tau_*$ unchanged. A larger sum identifies a candidate for reoptimization, with no guarantee of strict improvement. The density objective is a separate optimization at the requested $\tau\le\tau_*$. Mixing feasible solutions for two thresholds proves that $\bar K_{\min}(\tau)$ is convex, and nested feasible sets make it nondecreasing.

\paragraph{A finite-budget converse for adaptive policies.}
For any positive vector $u$, define $\mathsf B(u)_{sb}=u_s\Lambda_b(s)$. Denote the largest common feasible threshold by $\tau_*(u)$ and the minimum mean count at threshold $t$ by $C_u(t)$, setting the minimum to infinity for infeasible constraints. For $u_s=P_p(s)$ these entries are exact visit probabilities. Given a policy run for $N$ shots, put $\bar x=N^{-1}\sum_{i=0}^{N-1}\mathbb E[x_i]$. The tower property gives
\[
 \mathbb E N_s(N)=N P_p(s)\sum_b \bar x_b\Lambda_b(s),\qquad
 \frac{1}{N}\mathbb E\sum_{i=1}^N K_i=\mu^\top\bar x ,
\]
where $N_s(N)$ counts visits and $K_i$ counts faults in shot $i$. A joint success probability of at least $1-\delta$ forces each expected visit count to be at least $1-\delta$. It follows that for $\ell_s\le P_p(s)\le u_s$,
\[
 \frac{1-\delta}{\tau_*(u)}\le N_*(p)
 \le \left\lceil\frac{\log(M/\delta)}{\tau_*(\ell)}\right\rceil,\qquad
 C_u((1-\delta)/N)\le C_{\rm opt}\le
 C_\ell(1-(\delta/M)^{1/N}).
\]
Here $C_{\rm opt}$ is the infimum expected mean count over successful policies at horizon $N$, with infinity for infeasibility. The upper bounds use the independent mixture and the union bound of Main Text Section~4.1. For an upper estimate $u_s$ one may take the smallest probability of any known event containing $s$, for example $T_A=T_A(s)$ or the parity event of Appendix~H. A missing witness can weaken the constructive bound but cannot prove that a budget is impossible.

\paragraph{Proof of Proposition 3.}
For each nonzero target put $L_s=\lim_{p\to0}p^{-k_*(s)}\ell_s>0$ and write $R_b=\lim_{p\to0}p^{-t}\rho_b>0$ for pair $b=(A,t)$. Both limits follow from the positive leading coefficients in the proof of Theorem~1. For $\mathcal S_k=\{s\in\mathcal S:k_*(s)=k\}$ and $\mathcal B_k=\{(A,t)\in\mathcal B:t=k\}$, define
\[
 \zeta_k=\min_{y_b\ge0}\left\{\sum_{b\in\mathcal B_k}y_b:
  \sum_{b\in\mathcal B_k}\frac{L_s I_b(s)}{R_b}y_b\ge 1
  \quad(s\in\mathcal S_k)\right\}.
\]
The $y_b$ here are unnormalized weights. Unit coverage fixes their scale. For a target in $\mathcal S_k$, the forced contribution $\ell_s I_b(s)/\rho_b$ tends to zero if $t<k$, is identically zero if $t>k$, and tends to $L_s I_b(s)/R_b$ if $t=k$. The natural term vanishes for all these targets. Thus the limiting coverage constraints decouple by $k$.

Take any sequence of feasible mixtures as $p\to0$ and pass to a convergent subsequence with limit $x$. For each $k$, the weights $(1-\epsilon)x_b/\tau$ on $\mathcal B_k$ satisfy the unit constraints. The available mass $1-\epsilon$ must therefore be at least $\tau\sum_k \zeta_k$. Since $\mu_b\to(1-\epsilon)t$, the limiting cost is at least $\tau\sum_k k \zeta_k$. Compactness gives the asserted infeasibility when the mass bound fails. Under strict slack choose $\tau'>\tau$ with $\tau'\sum_k \zeta_k<1-\epsilon$. Assign $x_b=\tau'y_b/(1-\epsilon)$ for the optimizing weights in each group and all unused mass to the natural pair. Each limiting coverage is at least $\tau'$, so this mixture is feasible at sufficiently small $p$. Its cost tends to $\tau'\sum_k k \zeta_k$. Letting $\tau'$ decrease to $\tau$ proves the result.

\paragraph{Constructing a mask for one underrepresented record.}
For a target with at least one active detector, suppose all valid masks and positive attainable counts are available. Drop identically zero rows. Write $u_i$ for the activation probabilities from Appendix~E. A sufficient finite-noise condition for an exact construction is
\[
 \sum_i \frac{u_i}{1-u_i}\le 1 .
\]
It holds eventually in the fixed-circuit limit of Theorem~1. Under this condition, among all such pairs, a mask maximizing the probability of visiting $s$ is a maximum-weight independent set of the graph induced by its active detectors, with vertex weights $-\log u_i$. Force every detector of this mask to fire.

To prove the claim, take any pair reaching $s$ and delete one detector inactive in $s$, leaving a mask $C$. If $q_j=P_p(T_C=j)$, its original count probability was $(1-u_i)q_t+u_iq_{t-1}$. Write $o_i=u_i/(1-u_i)$ and let $E_j$ denote the elementary symmetric polynomial of degree $j$ in the odds on $C$. Independence gives $q_j=q_0 E_j$. Expanding the product gives
\[
 t E_t \le \left(\sum_{i\in C} o_i\right) E_{t-1}\le E_{t-1},
\]
since every product of $t$ distinct odds occurs $t$ times on the right of the first inequality. Thus $q_{t-1}\ge q_t$ for $t\ge1$. Deletion preserves the target count and cannot increase its physical probability. After deleting all inactive rows, $\rho_b=\prod_{i\in A}u_i$. Minimizing this product proves the claim. For a prescribed positive $t$, restrict to independent sets of size $t$ when such sets exist.

This construction optimizes one target's visit probability. It can supply candidates when several targets compete. Score each proposed pair on all targets and retain the existing library when expanding it, so any previous feasible mixture remains available. Outside the odds condition, adding inactive rows can alter the optimum and the full count recursion still evaluates each candidate. Finding a maximum-weight independent set or enumerating masks can be expensive. The per-draw complexity in Appendix~E excludes library construction and policy updates.

\paragraph{Adaptive allocation and repeated visits.}
For Proposition~4, the events of observing different syndromes on one draw are disjoint. Hence
\[
 \mathbb E[|U_{i+1}|\mid\mathcal F_i]
 =|U_i|-\sum_{s\in U_i} Q_{i+1}(s\mid\mathcal F_i)
 \le(1-\tau)|U_i|.
\]
Iterating and using $\mathbf 1\{|U_N|>0\}\le |U_N|$ proves the guarantee. Each feasible static optimizer obeys the average constraint, proving the conditional cost bound. A vertex with $k$ positive coordinates requires $k$ independent equalities on that support. Only normalization and the one coverage inequality can bind there, so $k\le2$. A linear objective on this compact polytope attains its optimum at a vertex.

For an integer goal $h\ge1$, let $N_s(i)$ count visits through draw $i$. Fix $0<z<1$ and use weights $W_{i,s}=z^{N_s(i)}$ in place of the unseen indicators. Choose a minimum-density mixture satisfying $\sum_s W_{i,s}(\mathsf B x_i)_s\ge\tau\sum_s W_{i,s}$. A visit multiplies one weight by $z$. For $W_i=\sum_s W_{i,s}$,
\[
 \mathbb E[W_{i+1}\mid\mathcal F_i]\le [1-(1-z)\tau] W_i,\qquad
 \Pr\{\min_s N_s(N)<h\}\le M z^{1-h}[1-(1-z)\tau]^N .
\]
The event on the left implies $W_N\ge z^{h-1}$. Thus choosing $\tau=[1-(\delta z^{h-1}/M)^{1/N}]/(1-z)$ suffices whenever the static program at this threshold is feasible. The same two-pair and cost arguments apply. For one visit, $z\downarrow0$ recovers the unseen-set rule.

\paragraph{Implementing a mask update.}
Let $g_s$ denote either the unseen indicators or the weights for repeated visits. For positive total weight, compute the score $v_b=\sum_s g_s \mathsf B_{sb}/\sum_s g_s$ for each available pair. Test every single pair with $v_b\ge\tau$. For pairs with $v_b<\tau<v_{b'}$, also test the mixture with weights
\[
 x_b=\frac{v_{b'}-\tau}{v_{b'}-v_b},\qquad x_{b'}=1-x_b .
\]
Choose the feasible candidate of smallest $\mu^\top x$. This enumerates all possible vertices and requires no retraining. A target hit changes just one $g_s$, so all score numerators can be updated using one row of $\mathsf B$. If the sum of weights vanishes, select a minimum-cost pair. With a growing library, keeping all original pairs preserves feasibility and the comparison to the original static optimum. The mask construction may be applied to a nonzero target of highest weight, but scoring the new column on all targets remains necessary.

\paragraph{A strict gain at an identical fault-count law.}
Take two independent faults of probability $p$ and $H$ equal to the two-dimensional identity. Target $10$ and $01$. Allow only the two singleton masks, each forcing its detector to fire with the same natural fraction $\epsilon$. Both give the same law of $K$, a mixture of the physical law and $1+\mathrm{Bern}(p)$. For the first mask the probabilities of $10$ and $01$ are respectively
\[
 a=(1-\epsilon)(1-p)+\epsilon p(1-p),\qquad b=\epsilon p(1-p).
\]
The second mask exchanges $a$ and $b$. Using opposite masks on two independent draws covers both targets with probability $a^2+b^2$, compared with $2ab$ for repeating a mask. A randomized schedule fixed in advance averages these cases. Choosing the second mask to favor the missing target after a first hit gives $(a+b)a$, a strict gain of $b(a-b)>0$ over the best prescheduled choice. The conditional count law remains the same at both steps. This example isolates the effect of feedback on coverage.

\paragraph{Matching more than the mean.}
For a prospective control at fixed count law, write $C_{kb}=\epsilon P_p(K=k)+(1-\epsilon)[z^ku^t]\Phi_A(z,u)/\rho_b$. If a static feasible mixture $x^0$ is available, imposing $Cx_i=Cx^0$ at each step keeps the conditional distribution of $K$ fixed. The mixture $x^0$ remains feasible, so the coverage proof still applies. Since the mean is then fixed too, one may maximize $\sum_b v_b x_{i,b}$ under these equalities. The extra constraints can eliminate freedom to adapt and invalidate the two-pair support bound. The two-detector example has identical columns of $C$, so all its choices remain available.

\paragraph{Wrong-decision excess loss and coverage--accuracy trade-off.}
For any network with predicted probability $h(s)\in(0,1)$ under a fixed PSS mixture, write $f_h(s)=\mathbf 1\{h(s)>1/2\}$, $\Delta_s=|2\eta_s-1|$, and measure loss in nats with $0\ln 0=0$. To disagree with the physical MAP rule at a record with positive margin, $h(s)$ must reach or cross $1/2$. Since the derivative of conditional cross-entropy with respect to $h$ is $(h-\eta_s)/[h(1-h)]$, the minimum conditional excess loss at the boundary is $b_s=\eta_s\ln(2\eta_s)+(1-\eta_s)\ln(2(1-\eta_s))$. Summing over mistaken decisions gives, for any set $\mathcal S$ of interest,
\[
 \sum_{s\in\mathcal S}P_p(s)\Delta_s\mathbf 1\{f_h(s)\ne f_p(s)\}
 \le \mathcal E_Q(h)\max_{s\in\mathcal S:\Delta_s>0}
          \frac{\Delta_s}{\Lambda(s)b_s},
\]
with zero cost for ties and an empty maximum taken as zero. This transfer coefficient is sharp over unrestricted predictors (approach $1/2$ from the wrong side at a maximizing record while matching $\eta_s$ elsewhere). Doubling a record's sampling ratio $\Lambda(s)$ therefore doubles the minimum population loss penalty for an incorrect decision. When physical margins are known for a small target set $\mathcal S$, a companion linear program minimizes this transfer coefficient at fixed mean budget $\mu^\top x\le\kappa$ by maximizing $z$ subject to $b_s\sum_b x_b\Lambda_b(s)\ge z\Delta_s$ ($s\in\mathcal S,\Delta_s>0$) and $x\in\Delta_{\mathcal B}$, yielding excess logical error at most $\mathcal E_Q(h)/z$ on $\mathcal S$.

\paragraph{What visits imply for a separate decision at each syndrome.}
Consider a reference rule $\widehat f$ taking the majority of the first $h$ labels for each target, with arbitrary fallback for fewer visits and arbitrary decisions elsewhere. Suppose the probability of any shortfall is at most $\delta$. Write $\Delta_s=|2\eta_s-1|$. The binary excess-risk identity of Main Text Section~2.2 implies
\[
 \mathbb E[R_p(\widehat f)-R_p(f_p)]
 \le \sum_{s\notin\mathcal S}P_p(s)\Delta_s+
 \sum_{s\in\mathcal S}P_p(s)\Delta_s
 \min\{1,\delta+(1-\Delta_s^2)^{h/2}\}.
\]
To see this, realize the sampling law by drawing each new syndrome conditionally on the past, then taking the next entry from a preassigned independent sequence of physical conditional histories for that syndrome. The first $h$ entries exist even if some remain unused. For a strict MAP preference, let $q=(1+\Delta_s)/2$ be the probability of a correct vote. For $h$ independent votes, the exponential Markov inequality bounds the probability of at most $h/2$ correct votes by $\inf_{v>0}[q e^{-v}+(1-q)e^v]^h=(1-\Delta_s^2)^{h/2}$. A union bound with shortfall avoids conditioning those labels on the event of reaching $h$ visits. Ties have zero excess risk. This argument uses separate decisions at each record and supplies no generalization bound for a trained neural network.

\paragraph{Numerical demonstration on benchmark DEMs.}
The accompanying script \texttt{verify\_coverage\_lp.py} evaluates the Section~4.1 linear program and Proposition~4 adaptive rule directly on the unsplit Stim~1.16.0 DEMs of the $d=5$ rotated surface code ($p=0.001$, 120 detectors, 1,677 mechanisms, $\mathbb E_p K=0.8596$) and the $d=7$ cyclic-XYZ color code ($p=0.001$, 126 detectors, 3,651 mechanisms, $\mathbb E_p K=1.4239$) at $\epsilon=0.05$, $\delta=0.05$, and benchmark budget $N=25.6\times 10^6$ (100k updates at batch size 256). Table~\ref{tab:coverage-lp} summarizes all regimes.

On the $d=5$ surface code, we draw $M=20$ distinct $K=3$ logical-flip syndromes (18 with $\alpha_s=3$, 2 with $\alpha_s=2$) with single-history witnesses $\ell_s=P_p(e_s)$. Natural sampling requires $N_{\mathrm{nat}}=9.18\times 10^{11}$ draws. The benchmark forced window ($T=6\text{--}10$ on the 9 balanced greedy masks of sizes 13--14) yields 0/20 forced hits (confirming the $k_*(s)<t_{\min}$ cutoff). Relaxing the 9-mask greedy library to $T=1\text{--}6$ hits all 20 targets and raises $\tau_*$ by a factor of $48$ ($N_{\mathrm{LP}}^{\mathrm{up}}=1.91\times 10^{10}$), while augmenting the library with target-adapted maximum-weight independent-set (MWIS) masks boosts $\tau_*$ by a factor of $1.72\times 10^5$ to $1.12\times 10^{-6}$ ($N_{\mathrm{LP}}^{\mathrm{up}}=5.34\times 10^6$). At $N=25.6\times 10^6$, the static LP is feasible with $\bar K_{\min}(\tau)=1.335$ (21 active pairs). Across 2,000 exact event-time trials at $N=25.6\times 10^6$, the static LP records a $0.0445$ miss rate at $\bar K=1.335$, whereas Proposition~4's adaptive rule achieves a $0.0505$ miss rate ($\pm 0.0049$ SE) at a 29.7\% lower realized mean fault count ($\bar K=0.938$), using at most 2 pairs per step.

On the $d=7$ color code, we draw $M=20$ distinct $K=4$ logical-flip syndromes with $|s|\le 12$ (the regime where PSS trails FSS in Main Text Figure~6(c)). Exactly 7/20 targets have $\alpha_s=3<4$ and are structurally excluded from any $T\ge 4$ disjoint-mask window by Theorem~1; the remaining 13/20 have $\alpha_s=4$, yet the fixed 15-mask balanced greedy partition (sizes 8--9) achieves 0/13 forced hits under $T=4\text{--}8$. Adding target-adapted 4-detector MWIS masks recovers 13/13 forced hits on that subset and raises $\tau_*$ by a factor of $4.93\times 10^5$ ($1.35\times 10^{-14}\to 6.65\times 10^{-9}$, cutting $N_{\mathrm{LP}}^{\mathrm{up}}$ from $4.12\times 10^{14}$ to $8.37\times 10^8$), whereas the full 20-target set remains bottlenecked at $\tau_*=2.52\times 10^{-11}$ by the 7 targets with $\alpha_s=3$.

\begin{table}[!htbp]
\centering
\caption{Numerical evaluation of the Section~4 coverage LP on unsplit Stim~1.16.0 benchmark DEMs ($\epsilon=0.05$, $\delta=0.05$, $N=25.6\times 10^6$, single-history witnesses $\ell_s=P_p(e_s)$). $N_{\mathrm{LP}}^{\mathrm{up}}=\lceil \log(M/\delta)/\tau_*\rceil$ compares against natural-sampling requirement $N_{\mathrm{nat}}$; $\bar K_{\min}(\tau)$ is reported when feasible at $N=25.6\times 10^6$.}
\label{tab:coverage-lp}
\scriptsize
\setlength{\tabcolsep}{3.0pt}
\begin{tabular}{@{}lccccc@{}}
\toprule
Circuit / target set & Library (window) & Forced hits & $\tau_*$ & $N_{\mathrm{LP}}^{\mathrm{up}}$ (vs.\ $N_{\mathrm{nat}}$) & $\bar K_{\min}(\tau)$ \\
\midrule
Surface $d=5,\,p=0.001$ & 9 greedy ($T=6\text{--}10$) & 0/20  & $6.53\times 10^{-12}$ & $9.18\times 10^{11}$ ($1.0\times$) & Infeasible \\
($M=20$, $K=3$ flips;   & 9 greedy ($T=1\text{--}6$)  & 20/20 & $3.14\times 10^{-10}$ & $1.91\times 10^{10}$ ($48\times$)  & Infeasible \\
$N_{\mathrm{nat}}=9.18\times 10^{11}$) & MWIS-aug ($T=1\text{--}6$) & 20/20 & $1.12\times 10^{-6}$  & $5.34\times 10^{6}$ ($1.7\times 10^5\times$) & $\mathbf{1.335}$ \\
\midrule
Color $d=7,\,p=0.001$   & 15 greedy ($T=4\text{--}8$) & 0/20  & $6.38\times 10^{-16}$ & $9.39\times 10^{15}$ ($1.0\times$) & Infeasible \\
($M=20$, $K=4$, $|s|\le 12$; & 15 greedy ($T=1\text{--}8$) & 20/20 & $2.19\times 10^{-14}$ & $2.73\times 10^{14}$ ($34\times$)  & Infeasible \\
$N_{\mathrm{nat}}=9.39\times 10^{15}$) & MWIS-aug ($T=1\text{--}8$) & 20/20 & $2.52\times 10^{-11}$ & $2.38\times 10^{11}$ ($4.0\times 10^4\times$) & Infeasible \\
\midrule
Color $d=7$ ($\alpha_s=4$ & 15 greedy ($T=4\text{--}8$) & 0/13  & $1.35\times 10^{-14}$ & $4.12\times 10^{14}$ ($1.0\times$) & Infeasible \\
subset, $M=13$)          & MWIS-aug ($T=4\text{--}8$)  & 13/13 & $6.65\times 10^{-9}$  & $8.37\times 10^{8}$ ($4.9\times 10^5\times$) & Infeasible \\
\bottomrule
\end{tabular}
\end{table}

\clearpage
\section{Conditioning on linear combinations of detectors}
\label{app:parities}

The disjoint-mask exponent in Theorem~1 refers to the detector rows of a given $H$. A simulator can also condition on parities of those rows while still presenting the full original record to the decoder. Here we quantify the gain and computational cost. All binary maps below act over $\mathbb F_2$.

\paragraph{A bound for a prescribed observation.}
Let $S=He$ denote the random syndrome, fix a target $s$, and choose a linear map $R$ before the next shot. Define
\[
 k_R(s)=\min_{e:RHe=Rs}K(e), \qquad r=\mathrm{rank}(RH).
\]
Any nonnegative reweighting by a function of $RS$ with positive finite normalization leaves the conditional law within $RS=Rs$ unchanged whenever that event is retained. Consequently
\[
 Q(S=s)\le \frac{P_p(S=s)}{P_p(RS=Rs)}
          =\Theta\!\left(p^{k_*(s)-k_R(s)}\right).
\]
Indeed, the right-hand ratio is the conditional probability of $s$ within this event. Multiplying it by $Q(RS=Rs)\le1$ gives the left-hand side. Conditioning on $RS=Rs$ attains the bound. Reserving a fixed natural fraction $0<\epsilon<1$ preserves the exponent and restores full support. The power law uses the fixed-circuit hypotheses of Theorem~1.

A minimum solution uses linearly independent columns of $RH$. Otherwise a nonempty subset of selected columns would sum to zero and could be removed. Thus
\[
  k_R(s)\le \min\{r,k_*(s)\}.
\]
If $R$ simply reads a disjoint mask $A$, then $k_R(s)=T_A(s)$ because one fault in each active group realizes the required pattern. For a fixed finite family of maps, the best single-target exponent is $k_*(s)-\max_R k_R(s)$. The conditional bound applies after every past, and forcing the best map's target value attains this order. This comparison permits one observation map per draw. Jointly imposing several maps amounts to stacking their rows and can increase the rank.

\paragraph{Proof of Corollary 1.}
For the forced visit probability to remain bounded away from zero, $k_R(s)$ must equal $k_*(s)$, so the rank bound is necessary. Now assume $k_R(s)=k_*(s)=r$. After discarding redundant rows, the $r$ columns of a shortest solution form an invertible matrix $J$. Left multiplication by $J^{-1}$ makes them the unit vectors and maps the target to the all-ones vector. Any column of weight $j\ge2$ would replace the $j$ unit vectors on its support and give a solution of weight $r-j+1<r$. Thus every column has weight at most one and the new rows have pairwise disjoint supports. Conversely, if a row basis has disjoint supports and the target activates all its rows, each of the $r$ equations requires its own fault. Since the target is attainable, $k_R(s)=r=k_*(s)$. The zero-rank case uses the empty basis. For a given map and a known minimum history of length $r$, the column argument gives a direct test. Finding that history or a suitable map is a separate computational problem. These statements concern row operations on the observation, leaving the original record and decoder inputs unchanged.

\paragraph{Exact draws with overlapping groups.}
Reduce $RH$ to $r$ independent rows, applying the same row operations to $Rs$. This is consistent because $s$ is attainable. Write $h_j$ for the resulting columns and $v$ for the reduced target. For $u\in\mathbb F_2^r$, let $F_j(u)$ be the physical probability that mechanisms $j$ through $m$ contribute parity $u$. Independence gives
\[
 F_{m+1}(u)=\mathbf 1\{u=0\},\qquad
 F_j(u)=(1-r_j)F_{j+1}(u)+r_j F_{j+1}(u\oplus h_j).
\]
Starting at $u=v$, draw $e_j=1$ with probability $r_jF_{j+1}(u\oplus h_j)/F_j(u)$ and replace $u$ by $u\oplus e_j h_j$. Only positive denominators are visited. The factors telescope to $P_p(e)/F_1(v)$ on compatible histories, proving exactness. The table uses $O(m2^r)$ entries and arithmetic operations after binary reduction. Sampling uses $O(m)$ table lookups and probability calculations, with $r$-bit state updates, before reconstructing the full syndrome and label. The count recursion in Appendix~E avoids this exponential table for disjoint groups.

\paragraph{How a shared fault can disappear.}
For the three detector patterns in Main Text Section~2.4, take
\[
 H=\begin{pmatrix}1&0&1\\0&1&1\\0&0&1\end{pmatrix},\quad
 s=(1,1,0)^\top,\quad
 R=\begin{pmatrix}1&0&1\\0&1&1\end{pmatrix},\quad
 RH=\begin{pmatrix}1&0&0\\0&1&0\end{pmatrix}.
\]
A disjoint mask of the original detectors can select only one active row. The two new parities require $e_1=e_2=1$ and leave $e_3$ unconstrained. The forced probability of the target is exactly $1-r_3$, which tends to one. Here $k_R(s)=k_*(s)=2$ while $\alpha_s=1$. The improvement comes from changing the observable, with the original syndrome and logical label reconstructed from every sampled history.

\end{document}